\RequirePackage[final]{graphicx}
\documentclass[aps, superscriptaddress, prx, twocolumn, 10pt,floatfix]{revtex4-2}
\usepackage[utf8]{inputenc}
\usepackage{amsmath}
\usepackage{amssymb}
\usepackage{amsfonts}
\usepackage{mathtools}
\usepackage[usenames,dvipsnames]{color}
\usepackage{braket}
\usepackage{dsfont}
\definecolor{myred}{RGB}{232, 38, 25}
\definecolor{myblue}{RGB}{10, 143, 219}
\definecolor{columbiablue}{RGB}{0,114,206}
\usepackage[colorlinks,allcolors=columbiablue,breaklinks]{hyperref}
\hypersetup{pdftitle={Chiral Pinning: Nonmixing Dynamics from Many-Body Zero Modes},
  pdfauthor={Pavel Kos, Kristian Knakkergaard Nielsen},
  pdfsubject={Condensed Matter - Statistical Mechanics; Quantum Physics},
  pdfkeywords={chiral symmetry, zero modes, ergodicity breaking, Loschmidt echo, Krylov space, XY ladders, Floquet circuits}}
\usepackage{enumitem}

\def\bk{{\bf k}}

\def\bi{{\bf i}}
\def\bj{{\bf j}}

\def\bn{{\bf n}}

\def\bS{{\bf S}}

\def\boldeta{{\pmb \eta}}
\def\calA{\mathcal{A}}
\def\calC{\mathcal{C}}
\def\calH{\mathcal{H}}
\def\calI{\mathcal{I}}

\def\calG{\mathcal{G}}

\def\calL{\mathcal{L}}

\def\calE{\mathcal{E}}

\def\calO{\mathcal{O}}

\def\calQ{\mathcal{Q}}
\def\calR{\mathcal{R}}
\def\calS{\mathcal{S}}
\def\calX{\mathcal{X}}

\def\nn{\nonumber}

\def\Ham{{ \hat{H} }}

\def\redbullet{{ \textcolor{myred}{\bullet} }}
\def\bluebullet{{ \textcolor{myblue}{\bullet} }}

\begin{document}
\title{Chiral Pinning: Nonmixing Dynamics from Many-Body Zero Modes}
\author{Pavel Kos}
\affiliation{Department of Physics, Faculty of Mathematics and Physics, University of Ljubljana, Jadranska 19, SI-1000 Ljubljana, Slovenia}
\author{Kristian Knakkergaard Nielsen}
\affiliation{Niels Bohr Institute, University of Copenhagen, Jagtvej 128, DK-2200 Copenhagen, Denmark}
\date{\today}

\begin{abstract}
We establish a new framework for nonergodic quantum dynamics: \emph{many-body chiral pinning}. We motivate two organizing principles behind this phenomenon: (P1) the presence of \emph{zero modes} protected by chiral symmetries and (P2) the emergence of \emph{structured mobility} in Krylov space in certain parameter regimes of the considered models, which enhances the overlap of certain initial configurations with the zero-mode subspace. We demonstrate this phenomenology in three families of spin models: Hamiltonian XY and scalar chiral ladders, as well as XY Floquet circuits. We numerically demonstrate that both the Loschmidt echo and the local magnetization retain an order-one memory of certain initial states, and show that this is robust to (local) disorder. Deep Krylov-space calculations reveal a core--halo structure that explains the exceptionally long-lived memory. Finally, we show that the effect persists for very large systems, and rigorous variational lower bounds establish that an order-one memory survives to very long times even in the thermodynamic limit, where its infinite-time fate remains open.
\end{abstract}

\maketitle

\section{Introduction}
The eigenstate thermalization hypothesis (ETH)  \cite{Deutsch1991,Srednicki1994,Rigol2008,Alessio2016,Garrison2018} provides a general framework for understanding thermalization in closed quantum many-body systems, and clarifies how a system may remain \emph{globally pure} and \emph{locally describable} by a thermal ensemble. At the same time, this framework makes it possible to understand otherwise very complex quantum many-body dynamics both at short times, where perturbative descriptions can be used, and at long times, where local observables approach thermal values according to ETH. 

In a concerted effort of experimental and theoretical investigations in recent years, several mechanisms have been identified that challenge this paradigm and lead to modified ergodic or even strongly nonergodic dynamics. This includes integrability \cite{Kinoshita2006,Rigol2007}, many-body localization (MBL) \cite{Abanin2019,Sierant2025}, Hilbert space fragmentation (HSF) \cite{Sala2020,Khemani2020,Scherg2021,Brighi2023,Adler2024,Yang2025a,Orlov2025}, and quantum many-body scars (QMBSs) \cite{Bernien2017,Turner2018,Serbyn2021,Bluvstein2021,Moudgalya2022,Desaules2022,Kerschbaumer2025,ShiraishiMori2017,LinMotrunich2019,SchecterIadecola2019,Chandran2023}. The success of these mechanisms comes from \emph{generalizable core principles}. For example, integrability is a consequence of an extensive number of conserved quantities \cite{Alessio2016}, while MBL suggests a mechanism for the breakdown of thermalization through localization of many-body eigenstates induced by disorder \cite{Abanin2019,Sierant2025}. Recently, \emph{chiral symmetries} have started to be considered in detail \cite{Schecter2018,Banerjee2021,Karle2021,Biswas2022,Jonay2025,BenAmi2025,Tan2025,Kos2026,Nicolau2026}, as their anticommutation with the system Hamiltonian can provide a large number of exactly degenerate zero energy eigenstates (zero modes), residing in the middle of the many-body spectrum. Hence, as long as interactions respect such a symmetry, this degeneracy and potential associated nonergodic behavior may remain \cite{Schecter2018,Kos2026}. In particular, we have previously shown \cite{Kos2026} that ferromagnetic domains remain \emph{localized} in spin-$1/2$ XY ladders, and that this effect is stabilized by the presence of a chiral symmetry, i.e., it is robust to perturbations that respect the symmetry. For such a mechanism to be interesting beyond the specifics of that model, it is important to ask the following set of questions:
\begin{enumerate}[label=(Q\arabic*)]    
    \item Can we formulate core principles by which nonergodic dynamics is stabilized by chiral symmetry?
    
    \item Is the phenomenon general and, thus, present in an entire class, or ideally, several classes of systems? 

    \item Is the phenomenon stable against disorder?
    
    \item Is the phenomenon stable upon increasing system size?
\end{enumerate}
We formulate the following core principles
\begin{enumerate}[label=(P\arabic*)]
\item \emph{Zero modes protected by chiral symmetry}: there exists a chiral symmetry, $\hat{\calC}$, enforcing a large zero-mode degeneracy lower bounded by $|{\rm tr}(\hat{\calC})|$. 

\item \emph{Structured mobility}: there is a free parameter in the model that can be tuned to achieve highly structured mobility in Krylov space, enhancing the overlap of certain initial configurations with the symmetry-protected zero-mode subspace. 
\end{enumerate}
behind the possible appearance of \emph{chiral pinning}. Here, P1 provides a way of \emph{constructing} models which can potentially host nonergodic dynamics. Additionally, when P1 is realized, P2 enforces the desired localization. The present Article will, thus, construct 3 families of models that exactly satisfy P1. Moreover, we will give extensive numerical evidence that P2 is realized to high accuracy in all considered models, and that it indeed \emph{is} stable against disorder. This, hereby, answers Q1--Q3 in the affirmative. Finally, we show that the effect survives for increasing system sizes (Q4), by a combination of numerical, perturbative and rigorous arguments. Concretely, rigorous lower bounds for the infinite ladders show that its time-averaged Loschmidt echo stays finite up to times $10^6$ in units of coupling. Throughout, statements about memory at arbitrarily long times refer to finite systems; whether the memory survives to infinite times in the thermodynamic limit remains open.

We note that these effects emerge even though \emph{kinetic constraints} \cite{vanHorssen2015,Lan2018,Rakovszky2020} play no significant role in the considered models. Frozen domain walls are known from the easy-axis XXZ chain, where the domain wall lies at the edge of the spectrum, next to gapped kink ground states, and does not melt for energetic reasons~\cite{KomaNachtergaele1997,MosselCaux2010,Misguich2019,Gamayun2019}. Here, in contrast, the domain wall has mean energy $E = 0$, in the middle of the spectrum, where a single XX chain melts ballistically~\cite{Antal1999,Stephan2017} and spin transport in XX ladders at high temperature is diffusive~\cite{Steinigeweg2014,Bertini2021}. A nearly stationary domain wall on two-leg XX ladders at strong rung coupling was observed numerically in Ref.~\cite{Hauschild2015} and attributed to rung energetics; this corresponds to the leading order of our strong-coupling analysis (Sec.~\ref{sec.size_pt}). Domain-wall melting has also been used as a probe of many-body localization~\cite{Hauschild2016} and of kinetically constrained dynamics~\cite{Brighi2024}. We also emphasize that the low subsystem entanglement entropy of some of the identified localized modes \cite{Kos2026} is reminiscent of QMBS. Unlike scars, the memory of the initial condition is not carried by a few special low-entanglement eigenstates. It is carried by the projection onto an exponentially degenerate, symmetry-protected zero-mode subspace. That projection is close to the product domain wall at strong coupling, but its Schmidt spectrum is essentially full rank, so entanglement of the projected state, as measured by R\'enyi entropies of small index, is not actually small. Moreover, the standard QMBS phenomenology of long-lived \emph{oscillations} starting from certain initial configurations is completely absent in the models considered here. In particular, we find that the massively degenerate zero-mode subspace arising due to the chiral symmetry is responsible for the observed memory.

Interestingly, the apparent localization in Krylov space does not persist uniformly to greater depths. Instead, we find a \emph{core--halo} structure, in which a strongly localized core is surrounded by a slowly decaying halo. This structure explains the exceptionally long-lived memory of the initial state, while making its ultimate stability in the thermodynamic limit nontrivial.

\section{Overview of main results}

\begin{figure*}[ht!]
    \centering
    \includegraphics[width=0.95\linewidth]{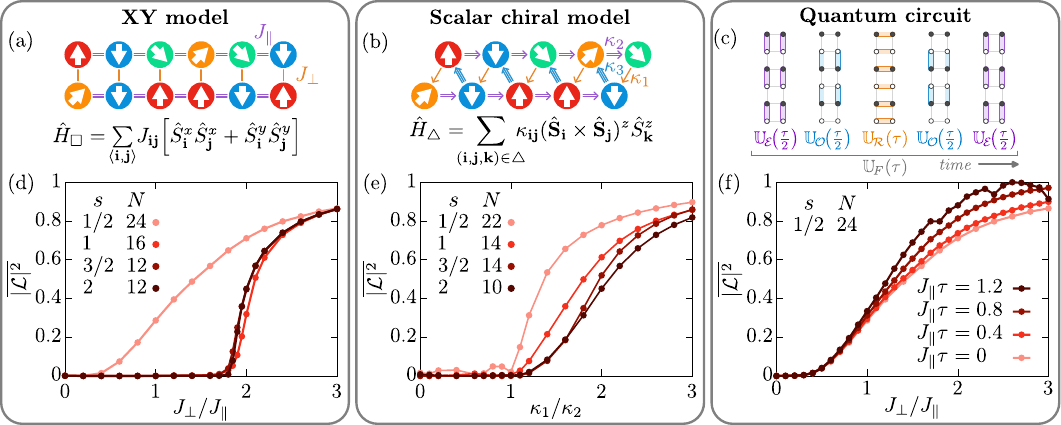}
    \vspace{-0.25cm}
    \caption{\textbf{Families of models considered and their nonergodicity.} XY model on the square lattice (a) and scalar chiral model (b) shown for spin $s = 3/2$, with a total of $2s + 1 = 4$ spin states. (c) Quantum circuit realization of the spin-$1/2$ XY model. (d),(e),(f) Time-average of the Loschmidt echo, $\left|\calL(t)\right|^2 = \left|\braket{\Psi(0)|\Psi(t)}\right|^2$, for indicated spin-$s$ and system size $N$ vs. the ratio of the spin couplings: $J_\perp / J_\parallel$ in (d),(f) and $\kappa_1/\kappa_2$ in (e). In (f), $\tau = 0$ is repeated from (d).}
    \label{fig:models_and_transitions}
    \vspace{-0.25cm}
\end{figure*}

We find that nonergodic dynamics induced by symmetry-protected zero modes emerges in the following three families of models. The first family is formed by generalizing our previous results on the spin-$1/2$ XY model \cite{Kos2026} to \emph{general} spin-$s$ square lattice ladders [Fig.~\ref{fig:models_and_transitions}(a)]. Analogously, the second family consists of \emph{scalar chiral models} on triangular lattices [Fig.~\ref{fig:models_and_transitions}(b)] showing the same qualitative behavior. The third family translates the XY Hamiltonian models to \emph{quantum circuits} [Fig.~\ref{fig:models_and_transitions}(c)], where the dynamics unfolds in discrete Floquet steps. This shows that nonergodic dynamics emerging from our core principles (P1 and P2) is not specific to a certain kind of spin coupling, lattice geometry, or even continuous Hamiltonian dynamics. Indeed, Figs.~\ref{fig:models_and_transitions}(d)--\ref{fig:models_and_transitions}(f) show that the Loschmidt echo, i.e. the return probability, becomes of $\calO(1)$ in certain parameter regimes of the considered models. In particular, while the $s=1/2$ XY model is special with $J_\perp^c \simeq 0.5 J_\parallel$ both in the Hamiltonian case [Fig.~\ref{fig:models_and_transitions}(d)] and in the circuit case [Fig.~\ref{fig:models_and_transitions}(f)], our results indicate that all investigated higher $s$ show a remarkably similar onset of strong domain-wall memory at $J_\perp^c \simeq 2 J_\parallel$ [Fig.~\ref{fig:models_and_transitions}(d)]. Moreover, the scalar chiral models seemingly feature a common critical value at the isotropic point, $\kappa_1^c = \kappa_2$, but with an onset of the Loschmidt echo that becomes softer for higher spin. 

In the rest of the Article, we establish the defining features of the discovered phenomenology. In particular, Secs.~\ref{sec.spin_lattice_models} and \ref{sec.quantum_circuits_floquet_index} define the considered spin models and quantum circuits in detail, and show that they all host \emph{exponentially} many zero modes, i.e. at least $(2s+1)^{N/2}$. It is these zero modes that sustain and stabilize the nonergodic behavior. 

Next, Sec.~\ref{sec.numerical_results} establishes that this nonergodicity manifests in qualitatively the same manner as in our previous work \cite{Kos2026}: ferromagnetic domain wall initial states are stable on arbitrarily long time scales, whereas \emph{anti}ferromagnetic defects lead to thermalization. 

Sec.~\ref{subsec.spectral_analysis} shows that apart from the zero mode subspace, the spectrum is \emph{chaotic} according to standard spectral statistics. In this sense, it is the zero-mode subspace protected by the chiral symmetry that is responsible for the observed memory. 

Sec.~\ref{subsec.disorder} shows that the discovered phenomenology is robust to disorder that respects leg or inversion symmetry for the XY models and inversion symmetry for the scalar chiral models. For the XY models in particular, this allows for \emph{local} disorder on each rung of the ladder \emph{without} distorting the nonergodic dynamics. 

Sec.~\ref{subsec.system_size} analyzes the system size dependence of the time-averaged Loschmidt echo. This analysis is, however, \emph{inconclusive} and may both be interpreted to give a thermodynamically stable effect \emph{and} a very slow decay of the Loschmidt echo as a function of system size, associated with a very large length scale for escaping nonergodic dynamics. We, therefore, supplement this analysis with a strongly improved Krylov space methodology. This finally shows that the \emph{structured mobility} of principle P2 above is realized up to a high depth in Krylov space. We also find, however, that deviations from this behavior occur at sufficiently high depth for all couplings. At fixed time, the system-size dependence of the Loschmidt echo converges, so that its thermodynamic limit can be followed up to times of several hundred $J_\parallel^{-1}$, where it is still slowly decreasing. Whether it saturates at later times remains open. Rigorous variational lower bounds nevertheless show that the time-averaged memory of the domain wall in the thermodynamic limit stays finite at least up to times $10^6/J_\parallel$ (at $J_\perp = 3J_\parallel$).

These robust and general findings call for experimental tests beyond our numerical reach, in analog quantum simulators \citep{Greiner2002,Jaksch1998,Roushan2017,Zhiguang2019,Zhu2022,Lunkin2026} \emph{and} using digital quantum computing platforms~\cite{Lloyd1996}. 

\section{Spin lattice models} \label{sec.spin_lattice_models}
We consider two families of spin models. Firstly, we generalize our previous findings of the spin-$1/2$ XY models in Ref.~\cite{Kos2026} to general spin-$s$ on bipartite lattices,
\begin{equation}
\Ham_\square  = \!\!\sum_{\bi \in \calE, \bj\in \calO} \!\! \!J_{\bi\bj}\! \left[ \hat{S}^x_\bi \hat{S}^x_\bj \!+\! \hat{S}^y_\bi \hat{S}^y_\bj\right]. \label{eq.XY_models} 
\end{equation}
In particular, we assume that a bi-partition of the system is possible such that couplings are \emph{only} present between the two parts, $\calE$, $\calO$. We will specifically analyze XY models on square lattices, in which case $\calE = \{\bi = (x,y) | x + y \; {\rm even}\}$ and $\calO = \{\bi = (x,y) | x + y \; {\rm odd}\}$ define the even and odd sublattices of the system, and will generally restrict ourselves to the case of nearest neighbor couplings $J_\parallel, J_\perp$, as illustrated in Fig.~\ref{fig:models_and_transitions}(a). We note, however, that our results in Secs.~\ref{sec.spin_lattice_models_chiral_symmetries} and \ref{sec.spin_lattice_models_witten_index} do not rely on this specific setup, but pertain more generally to Eq.~\eqref{eq.XY_models}, as long as the model is \emph{even} under inversion: $J_{\calI(\bf ij)} = + J_{\bf ij}$. Here, $\calI$ is the inversion through the center of the lattice; on the ladder it is the reflection along the ladder combined with the exchange of the two legs. Unitarily equivalent models to Eq.~\eqref{eq.XY_models}, and models with dressed couplings and the same symmetries, are discussed in Apps.~\ref{sec.equivalent_models} and \ref{app.dressed_models}.

Secondly, we analyze the scalar chiral spin model on triangular lattices,
\begin{align}
\Ham_{\triangle} = \sum_{(\bi,\bj,\bk) \in \triangle} \!\!\! \kappa_{\bf ij} (\hat{\bS}_\bi \times\hat{\bS}_\bj)^z\hat{S}_\bk^z,
\label{eq.H_triangular}
\end{align}
where the sum runs over all ordered cyclic triplets on nearest neighbor triangles, and where $(\hat{\bS}_\bi \times\hat{\bS}_\bj)^z = \hat{S}^x_\bi \hat{S}^y_\bj - \hat{S}^y_\bi \hat{S}^x_\bj$ is the $z$-component of $\hat{\bS}_\bi \times\hat{\bS}_\bj$. The model reduces to the \emph{isotropic} scalar chiral model with local terms of the form $(\hat{\bS}_\bi \times\hat{\bS}_\bj)\cdot\hat{\bS}_\bk$ when $\kappa_{\bf ij} = \kappa$. For what follows, it is crucial to note that the couplings in Eq.~\eqref{eq.H_triangular}, unlike the XY models in Eq.~\eqref{eq.XY_models}, are \emph{directed}. In analogy to the XY models, and as shown in Fig.~\ref{fig:models_and_transitions}(b), we mainly focus on translationally invariant couplings, $\kappa_{\bf ij} = \kappa_{\bi - \bj}$ that only depend on the \emph{direction} of the relative vector $\bi - \bj$ between the spins undergoing \emph{exchange}:  $\kappa_1 \equiv \kappa_{\swarrow} $, $\kappa_2 = \kappa_{\rightarrow} $, $\kappa_3 \equiv \kappa_{\nwarrow}$. We finally note that the results in Secs.~\ref{sec.spin_lattice_models_chiral_symmetries} and \ref{sec.spin_lattice_models_witten_index} only require the weaker condition of couplings that are \emph{odd} under inversion: $\kappa_{\calI(\bf ij)} = - \kappa_{\bf ij}$. 

\subsection{Chiral symmetries}  \label{sec.spin_lattice_models_chiral_symmetries}
When the scalar chiral model fulfills the oddness of the couplings under inversion, the Hamiltonian itself is also \emph{odd} under inversion, $\hat{\calI} = \prod_{\bi \in L} \widehat{\rm SWAP}_{\bi,\calI(\bi)}$: $\big\{\hat{\calI}, \Ham_\triangle\big\} = 0$. Hence, inversion is a \emph{chiral} symmetry of the model. Here, $L$ denotes the set of lattice sites on the \emph{left half} of the system. Moreover, notice that this leaves two free parameters in the model, $\kappa_1/\kappa_2$ and $\kappa_3/\kappa_2$, which we may use as control knobs in the same manner as $J_\perp / J_\parallel$ in the XY models. In the following, we set $\kappa_3 = \kappa_2$ for simplicity, so that $\kappa_1/\kappa_2$ is the only control parameter.

For the XY models in Eq.~\eqref{eq.XY_models}, inversion instead commutes with the Hamiltonian, $[\hat{\calI}, \Ham_\square] = 0$, provided that the couplings are inversion symmetric: $J_{\calI(\bi\bj)} = J_{\bi\bj}$. Both families of models also conserve the total magnetization $\hat{S}^z = \sum_\bi \hat{S}^z_\bi$: $[\hat{S}^z,\Ham_\square] = [\hat{S}^z,\Ham_\triangle] =0$, as well as the total spin flip operator,
\begin{align}
{\rm spin \, flip\!:}\:& \hat{\calX} = \prod_{\bi}\exp[i\pi(s - \hat{S}^x_\bi)]. 
\label{eq.spin_flip}
\end{align}
Finally, the XY models of Eq.~\eqref{eq.XY_models} additionally have a chiral sublattice symmetry
\begin{align}
{\rm sublattice\!:}\:& \hat{\calS} = \prod_{\bi \in \calE} \exp[i\pi(s - \hat{S}^z_\bi)]. 
\label{eq.sublattice_symmetry}
\end{align}
Here, $\hat{\calS}$ is a $\pi$-rotation of the spin around the $z$-axis on all sites in $\calE$, whereby
\begin{align}
\hat{\calS}\hat{S}^\alpha_\bi\hat{\calS} = -\hat{S}^\alpha_\bi,
\end{align}
for $\alpha = x,y$ and $\bi \in \calE$. Since $\Ham_\square$ only contains terms that are an \emph{odd power} of these operators on $\calE$ (specifically linear for the XY models in Eq.~\eqref{eq.XY_models}), $\hat{\calS}\Ham_\square\hat{\calS} = - \Ham_\square$, i.e. $\hat{\calS}$ is a chiral symmetry. 
$\hat{\calS}$ and $\hat{\calI}$ alone are already chiral symmetries of $\Ham_\square$ and $\Ham_\triangle$ respectively. We combine them, however, with symmetries commuting with the respective Hamiltonians to yield a stronger lower bound on the zero-mode subspace \cite{Schecter2018}. In particular, we form the operators
\begin{align}
\hat{\calC}_\square &= \hat{\calX} \hat{\calI} \hat{\calS}, \hspace{0.5cm} \hat{\calC}_\triangle = \hat{\calX} \hat{\calI},
\end{align}
which are \emph{chiral} symmetries~\cite{Asboth2016} of the XY [Eq.~\eqref{eq.XY_models}] and scalar chiral spin models [Eq.~\eqref{eq.H_triangular}], respectively: $\{\hat{\calC}_i ,\Ham_i\} = 0$ for $i = \square, \triangle$. For what follows about the Witten index theorem in Sec.~\ref{sec.spin_lattice_models_witten_index}, we may in principle break the individual symmetries separately. It is only essential to conserve the total chiral symmetries, $\hat{\calC}_\square,\hat{\calC}_\triangle$. 

\subsection{Witten index theorem} \label{sec.spin_lattice_models_witten_index}
From the chiral symmetries $\hat{\calC}_\square = \hat{\calX} \hat{\calI} \hat{\calS}$ of $\Ham_\square$ and $\hat{\calC}_\triangle = \hat{\calX}\hat{\calI}$ of $\Ham_\triangle$, we now derive a Witten index lower bound on the number of $E = 0$ eigenstates (zero modes) in the  $S^z = 0$ magnetization sector $\calH_0$, 
\begin{align}
\dim\ker_{\calH_0}(\Ham_i) = \dim_i(E = 0) \geq d_s^{N/2},
\label{eq.zero_mode_degeneracy}
\end{align}
for $i = \square, \triangle$ and where $d_s = 2s + 1$ is the local Hilbert space dimension on each site. Indeed, since $\{\hat{\calC}_i, \Ham_i\} = 0$ (for $i = \square, \triangle$), it follows that $\dim_i(E = 0) \geq | {\rm tr}_{\calH_0}(\hat{\calC_i})|$ \cite{Weinberg_1981,Witten1982,Sutherland1986,Lieb1989,Schecter2018,Kos2026}. Hence, we must compute the trace of the chiral symmetries. 

We first consider the XY models on bipartite lattices. To this end, we write a general spin product state in the $z$-basis as $\ket{m} = \otimes_\bi \ket{m_\bi}$, where $m_\bi = -s,-s + 1, \dots, s$, and note two key properties of the local terms in Eqs.~\eqref{eq.sublattice_symmetry} and \eqref{eq.spin_flip}
\begin{align}
\exp[i\pi (s -\hat{S}^z_\bi)] \ket{m_\bi} &= (-1)^{s - m_\bi} \ket{m_\bi}, \nonumber \\
\exp[i\pi (s - \hat{S}^x_\bi)] \ket{m_\bi} &= \ket{-m_\bi}.
\label{eq.rotate_comp_states}
\end{align}
While the upper line follows directly, the lower line {follows from the matrix elements of a $\pi$ rotation about the $x$ axis~\cite{Varshalovich1988}}. It follows that (with $\ket{m}\in\calH_0$)
\begin{align}
{\rm tr}_{\calH_0}(\hat{\calC}_\square) &= \sum_m \bra{m} \hat{\calX} \hat{\calI} \hat{\calS} \ket{m} \nonumber \\
&= \sum_m \prod_{\bi\in\calE} (-1)^{s-m_\bi} \prod_\bi \braket{m_\bi|-m_{\calI(\bi)}}. 
\end{align}
If the even sites, $\calE$, map to even sites under inversion, we can freely choose the $N/2$ spins on the left half of the system (each with $d_s = 2s + 1$ possible values), with the other half enforced by $m_\bi = -m_{\calI(\bi)}$. This happens, e.g., in square lattices $N = N_x \times N_y$ when both $N_x, N_y$ are even. In such cases, the phases $(-1)^{s-m_\bi}, (-1)^{s-m_{\calI(\bi)}}$ combine to $N/4$ factors of $(-1)^{2s}$. Therefore,
\begin{align}
{\rm tr}_{\calH_0}(\hat{\calC}_\square) &= (-1)^{sN/2} d_s^{N/2}.
\label{eq.trace_C_square}
\end{align}
Similarly, for the scalar chiral model on triangular lattices with $N$ even (again only over $\ket{m}\in\calH_0$), 
\begin{align}
\!\!\!{\rm tr}_{\calH_0}(\hat{\calC}_\triangle) &= \sum_m \prod_\bi \braket{m_\bi|-m_{\calI(\bi)}} = d_s^{N/2}\!. \!
\label{eq.trace_C_triangle}
\end{align}
In both cases, we, thus, arrive at the exponential zero-mode degeneracy in Eq.~\eqref{eq.zero_mode_degeneracy} in the zero magnetization sector. Note that the dimension of the $S^z = 0$ sector scales as $N^{-1/2} d_s^N$ [details are given in App.~\ref{app.Hilbert_space_dimension}]. Hence, the symmetry-enforced lower bound on the number of zero modes is an exponentially small fraction of the sector dimension.

\section{Quantum circuits}
\label{sec.quantum_circuits}

We next formulate a discrete-time version of the XY ladder. This allows us to test whether the nonergodic dynamics survives temporal Trotterization and, at the same time, provides a Floquet analogue of the zero-mode index derived above. The circuit construction and the index argument apply to general spin-$s$, although our circuit numerics in Sec.~\ref{sec.numerical_results} focus on $s=1/2$.

\subsection{Circuit construction}
\label{sec.quantum_circuits_construction}
For a nearest-neighbor bond $(\bi,\bj)$, let $\hat h_{\bi\bj} = J_{\bi\bj} (\hat S^x_\bi\hat S^x_\bj +\hat S^y_\bi\hat S^y_\bj)$ be the associated XY interaction. We partition the ladder Hamiltonian into two leg terms and one rung term,
\begin{align}
    \Ham_{\calE} &= \!\!\!\sum_{y,{\rm even\,} x} \!\!\! \hat h_{(x,y)(x+1,y)}, \notag \\ 
     \Ham_{\calO} &= \!\!\!\sum_{y,{\rm odd\,} x} \!\!\! \hat h_{(x,y)(x+1,y)},\;\;
    \Ham_\calR = \sum_{x} \hat h_{(x,0)(x,1)}.
    \label{eq.circuit_layer_hamiltonians}
\end{align}
In this way, $\Ham_\square = \Ham_{\calE} + \Ham_{\calO} + \Ham_\calR$. Each sum in Eq.~\eqref{eq.circuit_layer_hamiltonians} consists of non-overlapping bonds and can therefore be implemented as a parallel layer of two-spin gates. For $\calA\in\{\calE,\calO,\calR\}$, we define the corresponding layer unitary
\begin{equation}
    \mathbb U_\calA(t)=\exp(-it\Ham_\calA).
    \label{eq.FloquetXY_model}
\end{equation}
The full Floquet operator can be set up in several ways. We choose the symmetric second-order Trotterization 
\begin{align}
\!\!\!\!\! \mathbb U_F(\tau)
    ={}&\mathbb U_{\calE}\!\left(\frac{\tau}{2}\right) \!
        \mathbb U_{\calO}\!\left(\frac{\tau}{2}\right) \!
        \mathbb U_\calR(\tau) 
        \mathbb U_{\calO}\!\left(\frac{\tau}{2}\right) \!
        \mathbb U_{\calE}\!\left(\frac{\tau}{2}\right)\!, \!\!\!
    \label{eq.floquet_unitary}
\end{align}
visualized in Fig.~\ref{fig:models_and_transitions}(c). Note that this has \emph{palindromic} ordering: $\calE\calO\calR\calO\calE$. Because every layer conserves total magnetization, $[\hat S^z,\mathbb U_F(\tau)]=0$, the Floquet dynamics can be resolved into fixed-magnetization sectors just like the Hamiltonian dynamics. For small $\tau$, the Hamiltonian dynamics of the XY model is also restored,
\begin{equation}
    \mathbb U_F(\tau\ll 1)
    =\exp\!\left[-i\tau\Ham_\square
                  +\calO(\tau^3)\right].
    \label{eq.trotter_limit}
\end{equation}
At finite $\tau$, however, Eq.~\eqref{eq.floquet_unitary} defines an exact Floquet evolution in its own right.  We write its eigenvalues as $e^{-i\theta}$, where $\theta$ is the quasienergy modulo $2\pi$. After $n$ periods, the circuit has evolved for the time $t = n\tau$, and we quote circuit times as $J_\parallel t = J_\parallel\tau\, n$.

\subsection{Floquet index theorem}
\label{sec.quantum_circuits_floquet_index}

We now show that $\mathbb U_F(\tau)$ has exponentially many exact
quasienergy zero modes.  Such a mode satisfies
$\mathbb U_F(\tau)\ket{\psi} = \ket{\psi}$, corresponding to $\theta=0 \pmod{2\pi}$.

Consider the chiral operator
$\hat{\calC}_\square=
\hat{\calX}\hat{\calI}\hat{\calS}$. We assume that
inversion maps every layer in Eq.~\eqref{eq.circuit_layer_hamiltonians} to itself, including its
couplings.  Since $\hat{\calX}$ and $\hat{\calI}$ commute with
each layer Hamiltonian, whereas $\hat{\calS}$ anticommutes with it,
\begin{equation}
    \hat{\calC}_\square\Ham_\calA
    \hat{\calC}_\square=-\Ham_\calA,
    \qquad \calA\in\{\calE,\calO,\calR\}.
    \label{eq.floquet_chiral_generator}
\end{equation}
Note that $\hat{\calC}_\square$ is a Hermitian unitary and preserves the zero magnetization sector. Equation \eqref{eq.floquet_chiral_generator} implies the exact layer relation: $\hat{\calC}_\square\mathbb U_\calA(t) \hat{\calC}_\square = \mathbb U_\calA^\dagger(t)$. Together with the palindromic ordering in Eq.~\eqref{eq.floquet_unitary}, this implies the chiral symmetry of the full Floquet operator,
\begin{equation}
    \hat{\calC}_\square\mathbb U_F(\tau)
    \hat{\calC}_\square
    =\mathbb U_F^\dagger(\tau).
    \label{eq.floquet_chiral_symmetry}
\end{equation}
Consequently, quasienergies occur in pairs $\theta$ and $-\theta$: for a mode $\ket{\theta}$ with eigenvalue $e^{-i\theta}$, $\hat{\calC}_\square \ket{\theta}$ has eigenvalue $e^{+i\theta}$. Moreover, the Witten index theorem in the Hamiltonian case, giving $\dim(E = 0) \geq |{\rm tr}_{\calH_0}(\hat{\calC}_\square)|$, generalizes to
\begin{align}
\dim(\theta = 0) + \dim(\theta = \pi)  \geq |{\rm tr}_{\calH_0}(\hat{\calC}_\square)|.
\label{eq.Witten_index_floquet}
\end{align}
This is most easily verified by computing the trace in the zero magnetization eigenbasis $\{\ket{\theta}\in \calH_0\}$
\begin{align}
{\rm tr}_{\calH_0}(\hat{\calC}_\square) = \sum_{\theta \neq 0,\pi} \!\! \bra{\theta} \hat{\calC}_\square\ket{\theta} + \sum_{\theta = 0,\pi} \!\! \bra{\theta} \hat{\calC}_\square\ket{\theta}.
\label{eq.trace_theta}
\end{align}
Note that Eq.~\eqref{eq.floquet_chiral_symmetry} implies that $0 = \bra{\theta} \hat{\calC}_\square \mathbb U_F(\tau) - \mathbb U^\dagger_F(\tau)\hat{\calC}_\square\ket{\theta} = (e^{-i\theta} - e^{+i\theta}) \bra{\theta}\hat{\calC}_\square\ket{\theta}$. Therefore, for any $\theta \neq 0,\pi$, $\bra{\theta}\hat{\calC}_\square\ket{\theta} = 0$ and the first term in Eq.~\eqref{eq.trace_theta} vanishes identically. Finally, in the $\theta = 0,\pi$ subspaces, $\mathbb U_F = \mathbb U_F^\dagger$, and Eq.~\eqref{eq.floquet_chiral_symmetry} implies that common eigenvectors of $\mathbb U_F$ and $\hat{\calC}_\square$ can be formed. Since the eigenvalues of $\hat{\calC}_\square$ are simply $\pm 1$ (with multiplicity $n_\pm$), any nonzero value of $n_+ - n_- = {\rm tr}_{\calH_0}(\hat{\calC}_\square) = \sum_{\theta = 0,\pi} \!\! \bra{\theta} \hat{\calC}_\square\ket{\theta}$, hereby, means that there must be at least $|n_+ - n_-| = |{\rm tr}_{\calH_0}(\hat{\calC}_\square)|$ states at $\theta = 0, \pi$, confirming the general Witten index bound in Eq.~\eqref{eq.Witten_index_floquet}.

Moreover, in our specific case, this puts a lower bound on the number of states at $\theta = 0$ \emph{only}. To see why, we split the central rung layer as
$\mathbb U_\calR(\tau)=
[\mathbb U_\calR(\tau/2)]^2$ and define the half-step
\begin{equation}
    \mathbb V\!\left(\frac{\tau}{2}\right) =
    \mathbb U_\calR\!\left(\frac{\tau}{2}\right) 
    \mathbb U_{\calO}\!\left(\frac{\tau}{2}\right) 
    \mathbb U_{\calE}\!\left(\frac{\tau}{2}\right).
    \label{eq.floquet_half_period}
\end{equation}

The Floquet unitary then factorizes, which we show in two steps. First, writing $\mathbb U_\calA\equiv\mathbb U_\calA(\tau/2)$ for short, the split rung layer cuts Eq.~\eqref{eq.floquet_unitary} into two halves,
\begin{equation*}
    \mathbb U_F(\tau) = \big(\mathbb U_\calE\,\mathbb U_\calO\,\mathbb U_\calR\big)\big(\mathbb U_\calR\,\mathbb U_\calO\,\mathbb U_\calE\big)
    = \big(\mathbb U_\calE\,\mathbb U_\calO\,\mathbb U_\calR\big)\,\mathbb V.
\end{equation*}
 Second, Hermitian conjugation reverses the order of the layers, $\mathbb V^\dagger = \mathbb U^\dagger_\calE\,\mathbb U^\dagger_\calO\,\mathbb U^\dagger_\calR$. Using that $\hat{\calC}_\square\mathbb U^\dagger_\calA\hat{\calC}_\square = \mathbb U_\calA$ removes the conjugation once $\hat{\calC}_\square^2=\mathds 1$ is inserted between the layers, we have
$
    \hat{\calC}_\square\mathbb V^\dagger \hat{\calC}_\square
    = \mathbb U_\calE\,\mathbb U_\calO\,\mathbb U_\calR.
$
Therefore,
\begin{equation}
    \mathbb U_F(\tau) = \hat{\calC}_\square\mathbb V^\dagger \hat{\calC}_\square\,\mathbb V = \hat{\calC}_\square\hat{\calQ},
    \quad \hat{\calQ} = \mathbb V^\dagger \hat{\calC}_\square\,\mathbb V.
    \label{eq.floquet_chiral_factorization}
\end{equation}
Two properties of $\hat{\calQ}$ now give the bound. (a) $\hat{\calQ}$ is unitarily equivalent to $\hat{\calC}_\square$, so both have the same trace. (b) Multiplying Eq.~\eqref{eq.floquet_chiral_factorization} by $\hat{\calC}_\square$ from the left gives $\hat{\calQ} = \hat{\calC}_\square\mathbb U_F(\tau)$, hence $\bra{\theta}\hat{\calQ}\ket{\theta} = e^{-i\theta}\bra{\theta}\hat{\calC}_\square\ket{\theta}$ in the Floquet eigenbasis. As shown below Eq.~\eqref{eq.trace_theta}, these diagonal elements vanish unless $\theta = 0$ or $\pi$. We call the two remaining contributions $c_0 = \sum_{\theta=0}\bra{\theta}\hat{\calC}_\square\ket{\theta}$ and $c_\pi = \sum_{\theta=\pi}\bra{\theta}\hat{\calC}_\square\ket{\theta}$. Since $e^{-i\theta} = +1$ at $\theta=0$ and $-1$ at $\theta=\pi$,
\begin{equation*}
    {\rm tr}_{\calH_0} \hat{\calC}_\square = c_0 + c_\pi, \qquad
    {\rm tr}_{\calH_0} \hat{\calQ} = c_0 - c_\pi .
\end{equation*}
By (a) the two traces are equal, so $c_\pi = 0$ and $c_0 = {\rm tr}_{\calH_0} \hat{\calC}_\square = n_+ - n_-$: the entire index sits at $\theta = 0$. Finally, each term of $c_0$ has $|\bra{\theta}\hat{\calC}_\square\ket{\theta}| \leq 1$, so $c_0$ needs at least $|n_+ - n_-|$ terms, i.e., at least $|n_+ - n_-|$ states with $\theta = 0$.

Using Eq.~\eqref{eq.trace_C_square} for an $N_x \times 2$ ladder with even $N_x$, it follows that
\begin{align}
    \dim\ker_{\calH_0}
      \!\left[\mathbb U_F(\tau)-\mathds{1}\right] &= \dim(\theta = 0) 
    \geq |n_+-n_-| \notag \\
    &= \big|{\rm tr}_{\calH_0}
      \hat{\calC}_\square\big| = d_s^{N/2}.
    \label{eq.floquet_index}
\end{align}
As a result, the exponential zero-mode degeneracy is \emph{not} constrained to the Hamiltonian dynamics limit at small $\tau$ in Eq.~\eqref{eq.trotter_limit}, but generalizes to any finite $\tau$. This does not, however, by itself determine the dynamics of a particular initial state. Persistent nonergodic dynamics additionally requires appreciable overlap of that initial state with the protected subspace, which we examine numerically below. We also note that states at $\theta = \pi$ are in principle possible, but are \emph{not} protected by the chiral symmetry. 

We finally note that for the XY Floquet circuit as well as the XY Hamiltonian model $\Ham_{\square}$, inversion symmetry is not required to obtain an exponential bound. Indeed, replacing $\hat{\calC}_\square$ by the sublattice operator $\hat{\calS}$ gives
\begin{equation}
    \dim\ker_{\calH_0}
      \!\left[\mathbb U_F(\tau)-\mathds{1}\right], \dim\ker_{\calH_0}(\Ham_\square)
    \geq
    \big|{\rm tr}_{\calH_0}\hat{\calS}\big|.
    \label{eq.floquet_sublattice_index}
\end{equation}
In Appendix \ref{app.sublattice_symmetry_bound}, we show that this lower bound retains exponential scaling, $\big|{\rm tr}_{\calH_0}\hat{\calS}\big| \sim N^{-1/2} (\alpha d_s)^{N/2}$ for $N \gg 1$, lowered by a factor $\sim N^{-1/2} \alpha^{N/2}$ with respect to Eqs.~\eqref{eq.zero_mode_degeneracy} and \eqref{eq.floquet_index}. Here, $\alpha = 1$ for $s=1/2$ and all integer $s = 1, 2, \cdots$, whereas $\alpha \simeq 0.72$--$0.77$ for higher half-integer spin, $s \geq 3/2$. One can, hereby, retain exponentially many zero modes even in the presence of disordered couplings, as long as only opposite sublattices are coupled as in Eq.~\eqref{eq.XY_models}. For the Floquet circuit, it additionally requires that the second half of the drive uses the same layers as the first half in reverse order, retaining the palindromic structure.

\section{Numerical results} \label{sec.numerical_results}
In this section, we provide extensive numerical evidence that establishes nonergodic dynamics stabilized by chiral symmetries as a general framework. The dependence on system size and the thermodynamic limit are analyzed separately in Sec.~\ref{subsec.system_size}. 

\begin{figure*}[t!]
    \centering
    \includegraphics[width=1.0\linewidth]{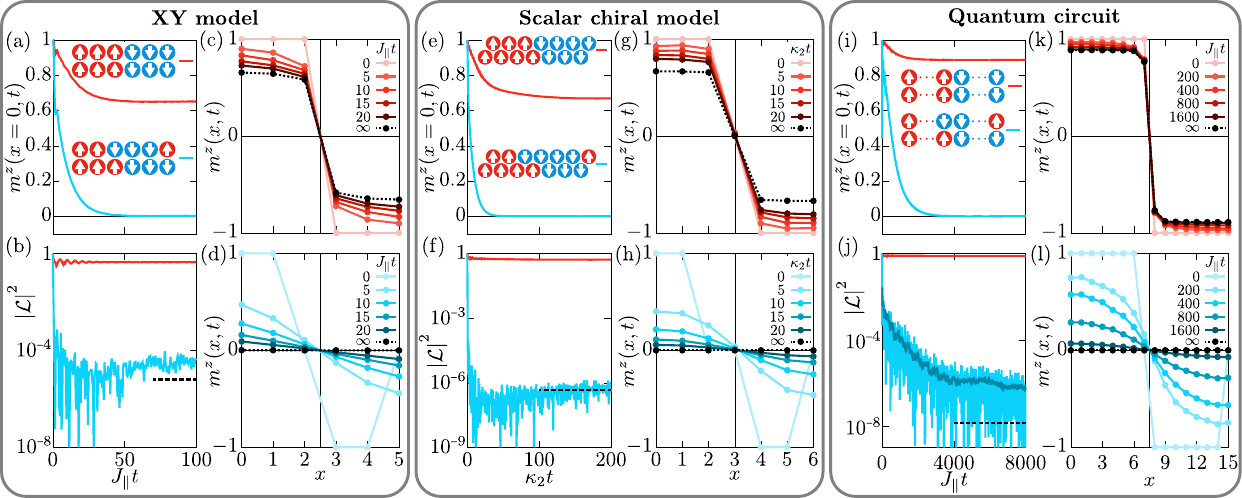}
    \vspace{-0.5cm}
    \caption{\textbf{Dynamics of the local magnetization and Loschmidt echo} for indicated initial states for the XY model [(a)-(d), $s = 3/2$, $N = 12$], the scalar chiral model on the triangular lattice [(e)-(h), $s = 3/2$, $N = 14$], and the quantum circuit [(i)-(l), $s = 1/2$, $N = 32$, $J_\parallel \tau = 0.8$]. (a),(e),(i) compare the local magnetization dynamics on the left edge for nonergodic [red lines] and ergodic initial states [blue lines]. (b),(f),(j) compare the corresponding Loschmidt echoes [Eq.~\eqref{eq.loschmidt}]. The dashed black lines are the expectation from Eq.~\eqref{eq.expected_loschmidt_average}.
    The dark blue line in (j) is a running average over 50 timesteps and is still decreasing. (c),(g),(k) and (d),(h),(l) show the magnetic profiles over the entire lattices for indicated times for the same nonergodic and ergodic initial states, respectively. The spin couplings are $J_\perp =  2J_\parallel$ for the XY Hamiltonian and quantum circuit models, and $\kappa_1 = 2\kappa_2$ for the scalar chiral model.}
    \label{fig:basic_dynamics}
    \vspace{-0.25cm}
\end{figure*}

\subsection{Dynamics} \label{sec.numerical_results_dynamics}
Our main claim is that the dynamics starting from certain  domain wall states is highly nonergodic and undergoes a rapid \emph{transition} as a function of a free parameter in the studied spin models. To show this, we compute the local magnetization dynamics, 
\begin{align}
m^z(x,t) = \frac{1}{s N_y} \sum_y \bra{\Psi(t)} \hat{S}^z_{(x,y)} \ket{\Psi(t)},
\label{eq.local_magnetization}
\end{align}
as well as the \emph{Loschmidt amplitude}
\begin{align}
\calL(t) = \braket{\Psi(0)|\Psi(t)},
\label{eq.loschmidt}
\end{align}
also known as the return amplitude. This provides both a local, $m^z(x,t)$, and a global, $\calL(t)$, observable of the system dynamics. We compute $\ket{\Psi(t)}$ for the Hamiltonian models with a Chebyshev expansion of the time-evolution operator (App.~\ref{sec.chebyshev}). The expectation from the eigenstate thermalization hypothesis is that the local magnetization should, on average, approach the value set by the associated thermal ensemble $\hat{\rho}(\beta_E) = \exp(-\beta_E \Ham)/Z$ at long times: $m^z(x,t) \to m_{\rm th}^z(x) = \frac{1}{s N_y} \sum_y {\rm tr} \left[ \hat{\rho}(\beta_E) \hat{S}^z_{(x,y)} \right]$. Here, $\beta_E$ is set by equating the average energy of the thermal state to that of the initial state: ${\rm tr}[\Ham \hat{\rho}(\beta_E)] = \bra{\Psi(0)} \Ham \ket{\Psi(0)}$. 

We will focus on initial states that are product states in the $S^z$-basis. Both the XY models, $\Ham_{\square}$, and the scalar chiral models, $\Ham_{\triangle}$, are, however, manifestly off-diagonal in the $S^z$-basis, whereby the average energy of such states vanishes identically: $\bra{\Psi(0)} \Ham \ket{\Psi(0)} = 0$. The associated effective temperature is, therefore, infinite: $T_E = 1/(k_B \beta_E) = \infty$, i.e., the thermal state is the infinite-temperature ensemble within the conserved symmetry sector of the initial state. For the circuits, which do not conserve energy, infinite temperature is expected for any initial state. As a result, the effective thermal state is completely featureless, and ETH, hereby, predicts that the local magnetization should vanish at long times $m^z(x,t) \to 0$. This describes complete delocalization of the spins on long timescales.  

As the Loschmidt amplitude is a global observable, the effective thermal state does not in the same manner set a long-time asymptotic value. However, the delocalization described above also means that we expect that the overlap of the initial state with any many-body eigenstate $\ket{E}$ is \emph{generic} and, thus, set by the inverse of the Hilbert space dimension: $\left|\braket{E | \Psi(0)}\right|^2 \sim [\dim(\calH)]^{-1}$ \cite{Deutsch1991}. As a result, the \emph{expected} temporal average of the Loschmidt echo, $|\calL(t)|^2$, in the presence of a zero-mode degeneracy $\dim(E = 0)$, is 
\begin{align}
\!\!\!\overline{|\calL(t)|^2} &= \lim_{T\to\infty} \frac{1}{T} \! \int_0^T \! dt\, \Bigg|\sum_E \left|\braket{E|\Psi(0)}\right|^2 e^{-iEt}\Bigg|^2 \notag \\
&= \sum_{E\neq 0} \left|\braket{E|\Psi(0)}\right|^4 + \left[\sum_{E = 0} \left|\braket{E|\Psi(0)}\right|^2 \right]^2 \notag \\
&\sim \frac{\dim(\calH) - \dim(E=0)}{\dim(\calH)^2} + \left[\frac{\dim(E=0)}{\dim(\calH)}\right]^2\!.\!\!
\label{eq.expected_loschmidt_average}
\end{align}
In this expression, we assume that there are no other degeneracies than those arising from the chiral symmetry, or at least that they play no significant role. When $\dim(E = 0) = 0$, Eq.~\eqref{eq.expected_loschmidt_average} gives the standard result that the temporal average of the Loschmidt echo is simply the \emph{inverse participation ratio} (IPR). Here, $\calH$ is the $S^z = 0$ sector; the smaller symmetry sector and the narrow energy distribution of the domain wall may raise this estimate only by a factor $\propto \sqrt{N}$, so it remains exponentially small in $N$.

In stark contrast to such generic behavior, we find that ferromagnetic domain wall states retain a memory of their initial state for arbitrarily long times. We showcase this for indicated spin couplings in Fig.~\ref{fig:basic_dynamics} for the three considered models. This shows that for the perfect ferromagnetic domain wall state (red curves), the local magnetizations [Figs.~\ref{fig:basic_dynamics}(a), \ref{fig:basic_dynamics}(e), \ref{fig:basic_dynamics}(i)] as well as the Loschmidt echoes [Figs.~\ref{fig:basic_dynamics}(b), \ref{fig:basic_dynamics}(f), \ref{fig:basic_dynamics}(j)] remain of order 1, very far from the thermal value. On the other hand, introducing an antiferromagnetic defect by a single swap of two spins (here from the middle of the lattice to the right end of the lattice) breaks this highly nonergodic behavior and instead features the expected thermalization of the local magnetization, as well as the exponential suppression of the Loschmidt echo. 

This behavior is also reflected in the retained magnetization profile over the entire lattice for the nonergodic initial states [Figs.~\ref{fig:basic_dynamics}(c), \ref{fig:basic_dynamics}(g), \ref{fig:basic_dynamics}(k)], whereas the ergodic initial states eventually melt into a homogeneous sample [Figs.~\ref{fig:basic_dynamics}(d), \ref{fig:basic_dynamics}(h), \ref{fig:basic_dynamics}(l)].

In Figs.~\ref{fig:models_and_transitions}(d)-\ref{fig:models_and_transitions}(f), we summarize these results for indicated spin values and system sizes, as well as Trotter steps for the quantum circuit. In particular, we show the time-averaged Loschmidt echo, $\overline{\left|\calL\right|^2}$, as a function of the free parameters $J_\perp / J_\parallel, \kappa_1/\kappa_2$. This shows that by adjusting these parameters, we can tune in and out of the regimes of nonergodic dynamics. In particular, for the $s = 1/2$ XY model we previously found a transition from ergodic to nonergodic dynamics around $J_\perp^{\rm c} = 0.5 J_\parallel$ \cite{Kos2026}. This carries over to the quantum circuits [Fig.~\ref{fig:models_and_transitions}(f)] and shows an \emph{enhanced} Loschmidt echo for larger Trotter steps. Moreover, in the Hamiltonian dynamics case [Fig.~\ref{fig:models_and_transitions}(d)], we find that for all the investigated $s > 1/2$, the transition is located around $J_\perp^{\rm c} = 2 J_\parallel$. Moreover, the curves for different $s > 1/2$ are remarkably similar. For the scalar chiral model, we find a similar transition at the isotropic point $\kappa_1^c = \kappa_2$ [Fig.~\ref{fig:models_and_transitions}(e)]. This demonstrates that the phenomenology we discovered in Ref.~\cite{Kos2026} is \emph{general}: general spin-$s$ XY models, scalar chiral models and quantum circuit implementations of the XY models all feature nonergodic behavior, controllable by a free parameter in the respective models.

\subsection{Spectral analysis} \label{subsec.spectral_analysis}

In this subsection, we clarify that apart from the nonergodic behavior of the zero mode subspace, the XY and scalar chiral models have chaotic spectra, whose eigenstate entanglement entropy follows the expectation from the eigenstate thermalization hypothesis. For what follows, we focus on spin $s = 2$ for the Hamiltonian models, though similar findings hold for any $s$. 

\begin{figure}[t!]
    \centering
    \includegraphics[width=1\linewidth]{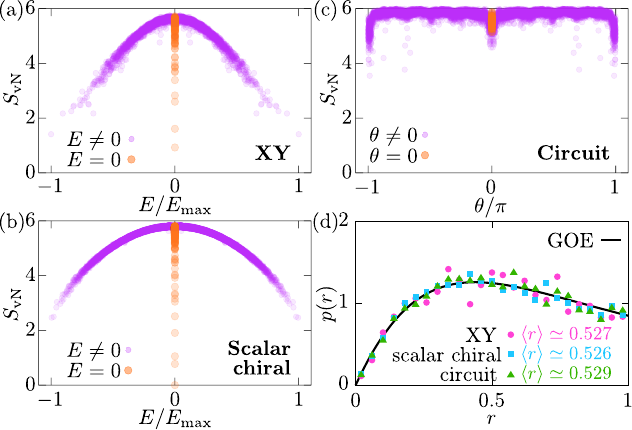}
    \vspace{-0.75cm}    
    \caption{\textbf{Spectral analysis.} (a),(b),(c) von Neumann entanglement entropy
    of each eigenstate, cut halfway along the ladder, against energy in (a),(b) and quasienergy $\theta$ in (c). Zero modes are shown in orange; being exactly degenerate they have no preferred basis, so values among them are not individually meaningful. (d) Adjacent gap distribution (AGD) for all states of positive energy (positive $\theta$), binned uniformly in intervals of width $\Delta r = 0.04$. The AGDs agree excellently with the GOE prediction of RMT (black line), as does its mean with $\langle r\rangle_{\rm GOE} \simeq 0.5307$. For each model, only energies in the largest symmetry sector are shown: $(S^z, X,\sigma_h,\sigma_v) = (0, +1,+1,+1)$ for $\hat H_\square$, $(S^z, X) = (0,+1)$ for $\hat H_\triangle$, and $(S^z, X,\sigma_h,\sigma_v, Q, \eta,\eta^z) = (0, +1, +1, +1, 0, 0, 0)$ for the circuit. For the XY model, $J_\perp = 2J_\parallel$, for the scalar chiral model, $\kappa_1 = 2\kappa_2$, and for both $N=8$, $s=2$. The Floquet circuit of the XY ladder uses $N=20$, $s=1/2$, $J_\perp = 2J_\parallel$ and Trotter step $J_\parallel\tau=1.6$.}
    \label{fig:spectral_analysis}
    \vspace{-0.25cm}
\end{figure}

We begin by investigating the von Neumann entanglement entropy, 
\begin{align}
S_{\rm vN}(E) = -{\rm tr}[\hat{\rho}_L(E) \ln(\hat{\rho}_L(E))], 
\label{eq.von_Neumann_entropy}
\end{align}
obtained from tracing out the right half of the system for each energy eigenstate $\ket{E}$: $\hat{\rho}_L = {\rm tr}_R[\ket{E}\bra{E}]$. Hence, we make an entanglement cut exactly halfway through the ladder. This is shown in Figs. \ref{fig:spectral_analysis}(a)-\ref{fig:spectral_analysis}(c). In this computation, we resolve all commuting symmetries of the models. For the scalar chiral model, this is only the spin flip symmetry $\hat{\calX}$ in Eq.~\eqref{eq.spin_flip}, whereas the XY models in addition to this have the two reflection symmetries $\hat{\sigma}_h, \hat{\sigma}_v$ along and across the ladder. For the circuit,  we replace the energy eigenstates $\ket{E}$ with the quasienergy modes $\ket{\theta}$ and use Eq.~\eqref{eq.von_Neumann_entropy} analogously to compute $S_{\rm vN}(\theta)$, focusing on spin $s = 1/2$. We note that $s = 1/2$ has the special feature that it possesses a large integrable subspace \cite{Znidaric2013}, as well as additional commuting symmetries $\hat{Q}, \hat{\boldeta}^2, \hat{\eta}^z$, where the latter two are pseudospin symmetries of the XY ladder. These are also resolved in Fig.~\ref{fig:spectral_analysis}. See Appendix \ref{app.additional_symmetries_XY_spin_half} for details.

Figures \ref{fig:spectral_analysis}(a)-\ref{fig:spectral_analysis}(c) show the resulting $S_{\rm vN}(E)$ [or $S_{\rm vN}(\theta)$]. These are seen to fall on a single well-defined line as a function of energy. Moreover, in the middle of the spectrum they are also close to the Page value $S_{\rm Page} \simeq (N \ln (d_s) - 1)/2$ \cite{Page1993,VidmarRigol2017}, for local Hilbert space dimension $d_s = 2s + 1$, the benchmark for random states in the full, unconstrained Hilbert space. Both of these characteristics are in line with the expectations of the eigenstate thermalization hypothesis. 

\begin{figure*}[th!]
    \centering
    \includegraphics[width=0.85\linewidth]{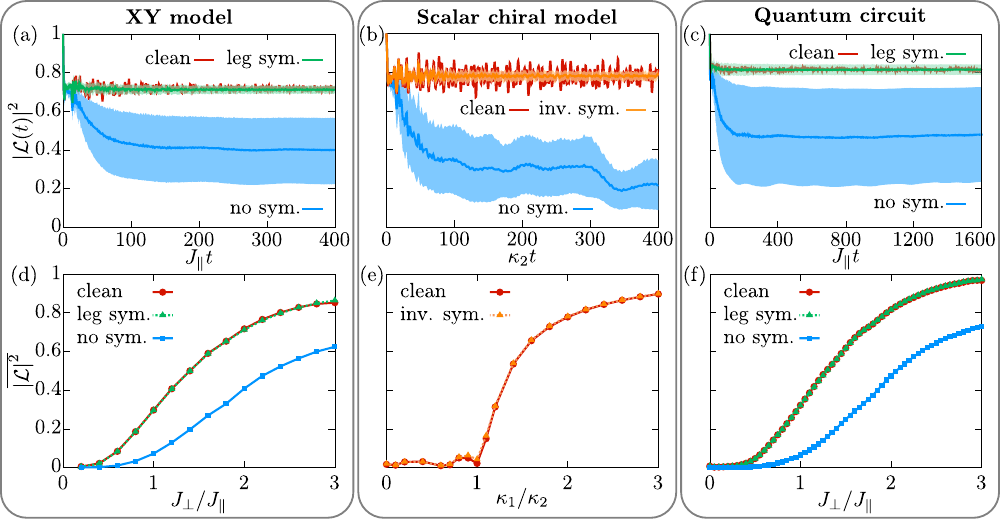}
    \vspace{-0.25cm}
    \caption{\textbf{Loschmidt echo in the presence of disorder.} (a),(b),(c) Loschmidt dynamics on the ladder with no disorder (red), leg symmetric disorder (green), inversion symmetric disorder (orange) and disorder without any spatial symmetry (blue) for $J_\perp = 2 J_\parallel$ in (a),(c) and $\kappa_1 = 2\kappa_2$ in (b). Lighter colors show the sample to sample fluctuations (the mean $\pm$ one standard deviation). For leg symmetric couplings in (a) and (c) and for inversion symmetric couplings in (b), the Loschmidt echo remains very close to the dynamics of the clean models. Moreover, absence of any spatial symmetry leads to significant lowering of the Loschmidt echo in (a),(c) and persistent decay in (b). (d),(e),(f) This behavior is also reflected in the time-averaged Loschmidt echo vs the ratio of the spin couplings [$J_\perp/J_\parallel$ in (d),(f) and $\kappa_1/\kappa_2$ in (e)]. We use spin $s = 1/2$ and $N = 20$ spins for the XY model and quantum circuit, whereas we use $N = 22$ spins for the scalar chiral model. For the quantum circuit, we use Trotter steps of $J_\parallel \tau =0.8$. For each value of the couplings, we sample over $50$ distinct disorder configurations.}
    \label{fig:disorder}
    \vspace{-0.25cm}
\end{figure*}

More quantitatively, we analyze the spectral statistics of the three models. To this end, we use a standard measure of quantum chaos from random matrix theory (RMT), namely the distribution, $p(r)$, of adjacent gaps \cite{Atas2013}
\begin{align}
r_n = \frac{\min(s_n, s_{n-1})}{\max(s_n, s_{n-1})} = \min\left(\frac{s_n}{s_{n-1}},\frac{s_{n-1}}{s_n}\right),
\label{eq.r_n_defined}
\end{align}
where $s_n = E_{n+1} - E_n$ is the $n$th gap. This analysis advantageously avoids the issue of unfolding the spectrum \cite{Oganesyan2007,Iversen2022}. Importantly, the XY models in Eq.~\eqref{eq.XY_models} commute with the time-reversal operator $\hat{\Theta} = \prod_\bi \exp(-i\pi \hat{S}^y_\bi) \hat{K}$, where $\hat{K}$ is the complex conjugation operator $\hat{K} i = -i \hat{K}$, and the scalar chiral models with $\hat{K}\hat{\calI}$, as $\Ham_\triangle$ is purely imaginary in the $S^z$ basis and odd under inversion. Finally, for the circuit, $\hat{K}\mathbb{U}_F\hat{K} = \mathbb{U}_F^\dagger$. RMT, thus, predicts that the adjacent gap distribution should follow the one predicted by the Gaussian Orthogonal Ensemble (GOE) \cite{Atas2013}; for the circuit, the appropriate ensemble is the circular orthogonal ensemble, whose bulk level statistics are the same. Figure \ref{fig:spectral_analysis}(d), hereby, shows the estimated distributions for the XY, scalar chiral and quantum circuit models, respectively. To avoid the influence of the chiral symmetries on the spectrum, we only use positive (quasi-)energies, $E > 0$ ($\theta > 0$), for this analysis. Moreover, to accurately assess quantum chaos, we again resolve all symmetries of the models. Upon doing so, we find that the spectrum of all three models closely follows the GOE prediction [see Appendix \ref{app.GOE_prediction} for details on GOE]. Consequently, while we have provided compelling numerical evidence that the zero mode subspace provides an avenue for nonergodic dynamics on arbitrarily long timescales, the bulk of the spectrum remains chaotic, well-described by random matrix theory and in line with the eigenstate thermalization hypothesis.

\subsection{Robustness to disorder} \label{subsec.disorder}
In this subsection, we analyze the stability of the nonergodic dynamics to the presence of static disorder. Generic disordered XX ladders are chaotic and diffusive~\cite{Ceven2026}, although they can host exponentially many exact atypical eigenstates~\cite{Znidaric2013,IadecolaZnidaric2019}.  We give strong numerical evidence that the XY model is robust to \emph{local disorder} as long as it is symmetric in the legs of the ladder, and that the scalar chiral model is robust to disorder as long as it respects \emph{inversion symmetry}. Moreover, when nonergodic behavior is retained, it very precisely follows the clean coupling behavior. 

We focus on the case of spin $s = 1/2$. The static disorder is imposed by drawing the couplings from uniform distributions around a specified mean value. For the XY model, we, thus, draw $J_{\bi\bj}$ from the uniform distributions over the intervals $[J_\parallel - \delta J_\parallel, J_\parallel + \delta J_\parallel]$ and $[J_\perp - \delta J_\perp, J_\perp + \delta J_\perp]$ depending on whether $(\bi,\bj)$ are nearest neighbors along or across the ladder, respectively. For the scalar chiral model, we similarly draw $\kappa_{\bf ij}$ from $[\kappa_1 - \delta \kappa_1, \kappa_1 + \delta \kappa_1]$ and $[\kappa_2 - \delta \kappa_2, \kappa_2 + \delta \kappa_2]$ depending on the orientation of $\bn = \bi - \bj$ (i.e., from the former interval if $\bn = \swarrow$ and from the latter if $\bn = \rightarrow,\nwarrow$). The disorder is set to vary the local couplings by $10\%$ of the mean: $\delta J_i = 0.1\, J_i$ for $i = \parallel, \perp$ and $\delta \kappa_i = 0.1 \, \kappa_i$ for $i = 1,2$ \footnote{For the XY model, we have checked that increasing the disorder by a factor of $2$ does not lead to any discernible change in the behavior we now describe.}. We focus on three disorder models: one with \emph{no} spatial symmetry, one with \emph{leg symmetric} couplings (for the XY model and quantum circuit), and one with \emph{inversion symmetric} couplings (for the scalar chiral model). 

Figure \ref{fig:disorder} shows the resulting dynamics of the Loschmidt echo $|\calL(t)|^2$ (i.e. the return probability) sampled over $50$ distinct disorder configurations. For the XY and quantum circuit models, we see that both in the detailed dynamical behavior [Fig.~\ref{fig:disorder}(a),\ref{fig:disorder}(c)] and in the long-time average [Fig.~\ref{fig:disorder}(d),\ref{fig:disorder}(f)] the leg symmetric couplings closely follow the clean coupling case. For couplings with no spatial symmetry, two interesting things happen at once. Firstly, the Loschmidt echo is significantly degraded, but remains nonzero (the Loschmidt echo remains stable out to at least $J_\parallel t = 2000$). Secondly, the sample to sample fluctuations become very pronounced. Hence, the dynamics starts to sensitively depend on the actual disorder configuration. 

Interestingly, the zero-mode degeneracy decreases in the same manner for the leg symmetric and fully disordered case (with no spatial symmetry). In particular, while the clean model has a degeneracy of at least $2^{N/2}$ (see Eq.~\eqref{eq.zero_mode_degeneracy}), the two disorder models both have a lowered bound: $d(E = 0) \geq \binom{N/2}{N/4} \simeq 2^{N/2}/\sqrt{\pi N/4}$ [see Appendix \ref{app.sublattice_symmetry_bound} for details]. Numerically, we find that on an $N = 8\times 2$ ladder this bound gives the \emph{exact} zero-mode degeneracy. The fact that the leg symmetric and no spatial symmetry cases behave so differently highlights a non-trivial interplay between the zero-mode degeneracy and the spatial symmetries of the model, and emphasizes that the very large lower bound of $2^{N/2}$ is \emph{not strictly necessary} to see strong nonergodic effects.

Strong-coupling perturbation theory in $J_\parallel/J_\perp$ (Sec.~\ref{sec.size_pt}) explains this difference. The domain wall couples to other configurations of zero rung energy at first order only if the two leg couplings at the domain wall differ. For leg-symmetric couplings, also with rung disorder, this coupling vanishes up to third order, and for inversion-symmetric couplings, which exchange the legs at the domain wall, it vanishes at first order; in both cases, the echo stays close to the clean one. Otherwise, the first-order coupling is detuned only by the rung disorder at the domain wall, which varies strongly between samples and explains both the reduced echo and the large sample-to-sample fluctuations.

For the scalar chiral model, we similarly compare the clean model to couplings with no spatial symmetry and inversion symmetric couplings. In the latter case, the full chiral symmetry $\hat{\calC}_\triangle$ is preserved, and the zero-mode degeneracy retains its large value of $d(E = 0) \geq 2^{N/2}$. Here, unlike in the XY model, inversion is the chiral symmetry itself, so without it the zero modes split away from zero already at first order. It is, therefore, not surprising that the nonergodic dynamics is retained. However, Figs.~\ref{fig:disorder}(b),(e) show that not only is it retained, it also \emph{matches} the result from the clean system, just as the leg symmetric case in the XY model. Finally, when the couplings have no spatial symmetry, there is no longer a lower bound on the number of zero modes. Indeed, exact diagonalization on a system of $N = 16$ spins for certain disorder configurations with no spatial symmetry yields \emph{no exact zero modes}. Unsurprisingly, therefore, the Loschmidt echo shows persistent decay over time [Fig.~\ref{fig:disorder}(b)]. We emphasize, however, that it retains two interesting features. Firstly, the decay is slow: it takes hundreds of $\kappa_2 t$ before it degrades significantly. Secondly, the large sample to sample fluctuations observed also in the XY model reappear here. These large sample-to-sample fluctuations suggest a lack of self-averaging \cite{Schiulaz2020,Matsoukas2023}: the dynamics sensitively depends on the actual coupling configuration. The slow decay suggests that this first-order splitting has a surprisingly small prefactor. 

\section{System size analysis} \label{subsec.system_size}

In this section, we analyze how the memory of the domain wall depends on the system size. The numerical evaluation of the echo at accessible system sizes alone cannot settle the thermodynamic limit (Fig.~\ref{fig:system_size_analysis}). We therefore analyze the zero mode in Krylov space (Sec.~\ref{sec.size_krylov}), connect it to an averaged Loschmidt amplitude (Sec.~\ref{sec.size_GN}), explain its main effects by perturbation theory (Sec.~\ref{sec.size_pt}), and use the averaged Loschmidt amplitude to follow the infinite ladder in time and to bound it (Sec.~\ref{sec.size_tdl}). 

\subsection{\texorpdfstring{System-size dependence of the Loschmidt echo}{System-size dependence of the Loschmidt echo}} \label{sec.size_echo}
\begin{figure}[t!]
    \centering
    \includegraphics[width=1\columnwidth]{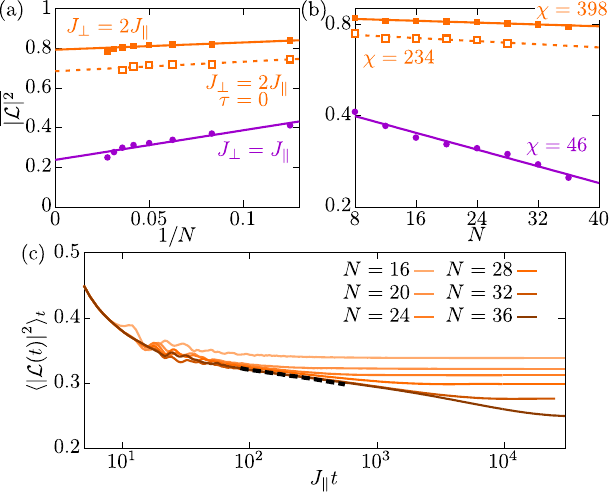}
    \vspace{-0.75cm}
    \caption{\textbf{System size analysis of the Loschmidt echo.}
    (a),(b) Long-time Loschmidt-echo plateau $\overline{|\calL|^2}$ for indicated spin couplings (orange squares and purple dots) for the quantum circuit at $J_\parallel \tau = 0.8$, together with the $\tau = 0$ Hamiltonian XY result at $J_\perp/J_\parallel = 2$ (empty squares), plotted against $1/N$ with linear fits in (a) and on a logarithmic axis against $N$ with exponential fits $2^{-N/\chi}$ in (b). (c) Running mean of the Loschmidt echo  [Eq.~\eqref{eq.moving_average_loschmidt}] versus $J_\parallel t$ at $J_\perp/J_\parallel = 1$ across system sizes $N = 16$--$36$ (light to dark orange). The dashed black line shows the fixed-time $N \to \infty$ exponential extrapolation for $J_\parallel t \in [85,560]$.}
    \label{fig:system_size_analysis}
    \vspace{-0.25cm}
\end{figure}

Figure~\ref{fig:system_size_analysis} presents the plain system-size dependence of the domain-wall memory for spin $s = 1/2$ for the Floquet quantum circuit with timesteps $J_\parallel \tau = 0.8$. In the late-time plateau [Figs.~\ref{fig:system_size_analysis}(a),(b)], $\overline{|\calL(t)|^2}$ decreases only weakly with the number of spins $N$, remaining of order unity across all investigated system sizes (up to $N = 36$). This is more than $10^{9}$ times the inverse Hilbert-space dimension $\binom{N}{N/2}^{-1}$, and still more than $10^6$ times the ergodic expectation of Eq.~\eqref{eq.expected_loschmidt_average}~\footnote{Accounting for the symmetry sector and the narrow energy distribution of the domain wall.}, which includes the exponentially many zero modes. This simultaneously illustrates that we cannot unambiguously distinguish between a finite asymptotic limit $\left|\calL\right|^2 \sim \calO(1) + \calO(N^{-1})$ [Fig.~\ref{fig:system_size_analysis}(a)] and a slow exponential decay, $\left|\calL\right|^2 \sim 2^{-N/\chi}$ with an unusually large length scale $\chi \gg 1$.  For comparison, ergodic dynamics would give $\left|\calL\right|^2 \sim N\,2^{-N}$ [Eq.~\eqref{eq.expected_loschmidt_average}], i.e., $\chi \simeq 1$.

To further analyze this weak system size dependence, we show in Fig.~\ref{fig:system_size_analysis}(c) the running temporal average from $t = 0$,
\begin{align}
\braket{\left|\calL(t)\right|^2}_t = \frac{1}{n+1} \sum_{j=0}^{n} \left|\calL(j\tau)\right|^2, \qquad t = n\tau,
\label{eq.moving_average_loschmidt}
\end{align}
which smooths out the oscillations. At short times ($J_\parallel t \lesssim 15$), all sizes from $N = 16$--$36$ collapse onto a single curve. Beyond this initial transient, they drift slowly downward  along a common trend, before peeling off one by one into their respective finite-size plateaus. Before saturating, the finite-size corrections decay roughly as $e^{-N/\xi}$ with $\xi \approx 4$--$7$, which gives the fixed-time extrapolation to $N \to \infty$ for $J_\parallel t \in [85,560]$ (dashed black line); at later times, these data alone do not determine the thermodynamic limit.

\subsection{\texorpdfstring{Krylov space and structured mobility}{Krylov space and structured mobility}} \label{sec.size_krylov}
To make progress, we turn to the zero-mode weight of the domain wall, which sets its infinite-time memory, $w_0 = \bra{\Psi(0)}\hat{P}_0\ket{\Psi(0)}$, where $\hat{P}_0 = \sum_{E = 0} \ket{E}\bra{E}$ is the projection onto the zero mode subspace. As this is most easily analyzed in the Hamiltonian models, we stick to those here. In particular, we form a Krylov basis $\{\ket{K_n}\}_{n = 1}^K$ generated from $\ket{K_1} = \ket{\Psi(0)}$. This maps the XY and scalar chiral models to  effective one-dimensional chains
\begin{align}
\!\!\Ham_{\rm eff}[\ket{K_1}] = \sum_{n \geq 1} \beta_{n+1} \left[ \ket{K_{n+1}}\bra{K_{n}} + \ket{K_{n}}\bra{K_{n+1}}\right],\!\!
\label{eq.Krylov_chain}
\end{align}
with Lanczos coefficients $\beta_n$. Importantly, the chiral symmetry forces all onsite terms $\sim \alpha_n \ket{K_n}\bra{K_n}$ to be zero. This follows specifically from the fact that the initial state is a chiral eigenstate: $\hat{\calC}_\square \ket{K_1}, \hat{\calC}_\triangle \ket{K_1}  = \pm \ket{K_1}$ \cite{Kos2026}. As a result of the simple structure in Eq.~\eqref{eq.Krylov_chain}, we can form the exact zero mode with the largest possible overlap with the domain wall, $\ket{\Phi_0} \propto \sum_{k = 0} (-1)^k \sqrt{d_k}\ket{K_{2k + 1}}$~\cite{Yates2020}. This has support only on \emph{odd} Krylov sites, with weights
\begin{align}
d_k = \prod_{n=1}^{k} \left(\frac{\beta_{2n}}{\beta_{2n + 1}}\right)^2,
\label{eq.Krylov_weights}
\end{align}
setting $d_0 = 1$. Normalizing $\ket{\Phi_0}$ then gives us the relations 
\begin{align}
w_0 = \frac{1}{S_\infty}, \hspace{0.25cm}
S_n = \sum_{k=0}^{n} d_k.
\label{eq.w0_S}
\end{align}
The zero-mode weight of the domain wall $w_0$ connects to
$S_\infty$, which measures the domain wall's delocalization in Krylov space~\cite{Rabinovici2022}, since $S_\infty = \infty \Leftrightarrow  w_0 = 0$. We generally find that nonzero-energy contributions to the Loschmidt echo plateau are negligible (below $0.2\%$ for $N \geq 16$), and the long-time average is then simply $\overline{|\calL|^2} \simeq w_0^2$. Since $d_k > 0$, every finite truncation provides an upper bound, $w_0 \leq S_n^{-1}$ for any $n$. 

So far this characterization is identical to our previous studies \cite{Kos2026}. Here, however, we substantially extend our previous findings in two important ways: one technical and one conceptual. Firstly, on the technical side and with extensive use of current top large language models (LLMs), we implement a greatly improved Lanczos algorithm that lets us access much larger depth in Krylov space. This gives us \emph{exact} Lanczos coefficients $\beta_n$ in the \emph{thermodynamic limit} for 9 times larger $n$ compared to the direct method we used in Ref.~\cite{Kos2026}, and \emph{approximate}, yet still highly accurate, Lanczos coefficients for up to 50 times larger $n$. 

\begin{figure}[t!]
    \centering
    \includegraphics[width=1\columnwidth]{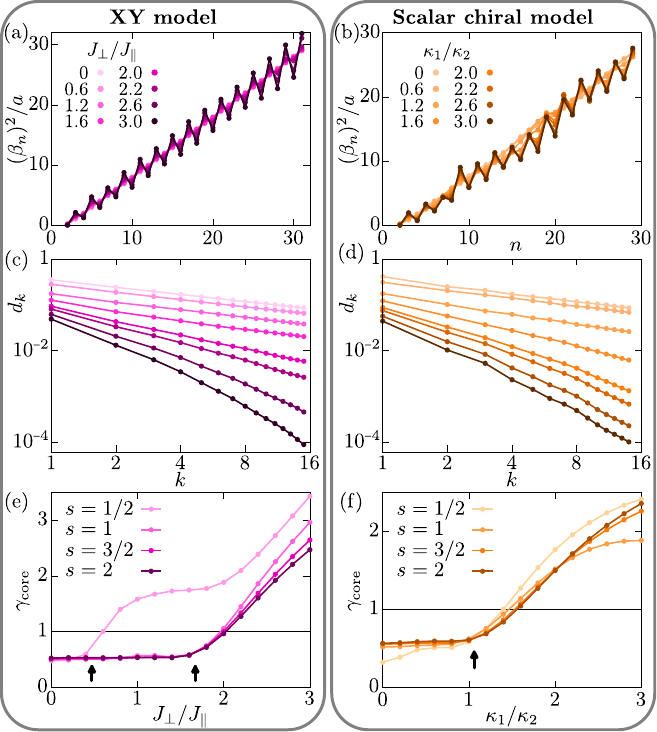}
    \vspace{-0.75cm}
    \caption{\textbf{Structured mobility in Krylov space.} (a),(b) Squared Lanczos coefficients $\beta_n^2$ in the thermodynamic limit normalized to their linear slope $a$ for indicated values of the spin couplings. (c),(d) Associated zero-mode coefficients, $d_k$ showing power-law scaling up to intermediate depths in Krylov space. (e),(f) We fit the core ($k \in [4,13]$) with a power-law $\sim k^{-\gamma_{\rm core}}$. The values at which $\gamma_{\rm core}$ starts to increase from its $J_\perp/J_\parallel, \kappa_1/\kappa_2 \ll 1$ plateaus (black arrows) fit quantitatively with the transition in the Loschmidt echo at finite size depicted in Fig.~\ref{fig:models_and_transitions}.}
    \label{fig:krylov_analysis_core}
    \vspace{-0.25cm}
\end{figure}

This leads to the second, conceptual, advance. We find that the previously discovered even-odd \emph{staggering} of the Lanczos coefficients $\beta_n$ generalizes to general spin $s$ and applies equally well both to the XY and scalar chiral models. This is exemplified by $s = 3/2$ in Figs.~\ref{fig:krylov_analysis_core}(a) and \ref{fig:krylov_analysis_core}(b), respectively. This is the hallmark of principle P2 of the Introduction: the \emph{structured mobility}. Consequently, and as shown in  Figs.~\ref{fig:krylov_analysis_core}(c) and \ref{fig:krylov_analysis_core}(d), Eq.~\eqref{eq.Krylov_weights} leads to a continued decay of the zero mode coefficients $d_k$, as the odd coefficients $\beta_{2n+1}$ are systematically larger than the even $\beta_{2n}$. 

From here, we infer that the coefficients of the zero mode initially show a robust power-law decay
\begin{align}
d_k \sim k^{-\gamma_{\rm core}}.
\label{eq.core_power_law}
\end{align}
Fits of the numerical data to Eq.~\eqref{eq.core_power_law} result in the extracted \emph{core} power-law decays in Figs.~\ref{fig:krylov_analysis_core}(e) and \ref{fig:krylov_analysis_core}(f). We note that the values of the spin coupling ratios $J_\perp/J_\parallel$, $\kappa_1/\kappa_2$, at which $\gamma_{\rm core}$ starts to significantly increase, quantitatively fit the transition in the long-time Loschmidt echo extracted in Fig.~\ref{fig:models_and_transitions}. Moreover, the emergent universality of $s > 1/2$ in the XY model and all investigated spin-$s$ in the scalar chiral model are also reflected in this behavior of $\gamma_{\rm core}$.

\begin{figure*}[t!]
    \centering
    \includegraphics[width=1\textwidth]{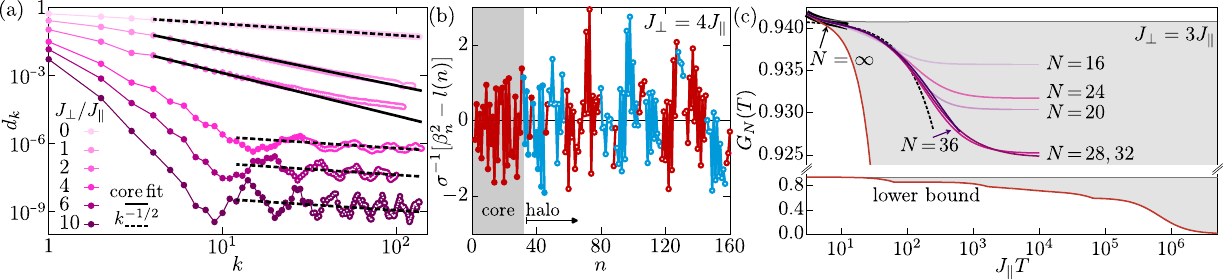}
    \vspace{-0.75cm}
    \caption{\textbf{Deep Krylov analysis.} (a) Zero mode coefficients for the $s = 1/2$ XY model for indicated values of the spin couplings. Filled dots are numerically exact results, whereas empty dots are approximate. The estimated errors on the latter are smaller than the point size and are not shown. Solid black lines show the power-law fits of the core. Dashed black lines show $k^{-1/2}$ scaling. (b) Deviations from linearity of the Lanczos coefficients for the $s = 1/2$ XY model at $J_\perp = 4 J_\parallel$ (linear fit subtracted and normalized to average standard deviation $\sigma$). The oscillations at high depth in (a) are associated with \emph{switches} in the staggering of the Lanczos coefficients (red and blue colors in (b)); their origin is shown in Fig.~\ref{fig:halo_data}(b). (c) Loschmidt amplitude averaged with an exponential cutoff at time $T$ [$G_N(T)$ in Eq.~\eqref{eq.GN}] at $J_\perp = 3J_\parallel$, on a broken vertical axis. Colored lines: $N = 16$--$36$ (light to dark), from the finite-$N$ Lanczos chains. Black: the infinite ladder from the $d_k$ in (a), which reach $J_\parallel T \approx 12$. Dashed: $w_{\rm core} - \pi C T$ of Eq.~\eqref{eq.halo_linear} from the $1/E^2$ tail of the halo. Grey: the region in which $G(T)$ of the infinite ladder must lie, bounded from above by the exactly known Lanczos coefficients and from below (red) by the variational bound of Eq.~\eqref{eq.cluster_bound} with the trial states of Appendix~\ref{app.trial_states}.}
     \label{fig:krylov_analysis_deep}
    \vspace{-0.25cm}
\end{figure*}

If this structured mobility of the core were to extend \emph{indefinitely}, $\gamma_{\rm core} > 1$ would characterize a regime with thermodynamically stable zero modes: $S_\infty = \sum_k d_k < \infty$ $\Leftrightarrow$ $w_0 > 0$ \cite{Kos2026}. To put this to the ultimate test, we analyze the Lanczos coefficients up to a very high depth in Krylov space using our improved algorithm. The result of this analysis is shown for indicated spin couplings in Fig.~\ref{fig:krylov_analysis_deep}. From here, we infer two important characteristics
\begin{enumerate}
 \item For all $J_\perp > 0$ and at sufficiently high Krylov depth, $d_k$ starts to systematically deviate from the core power-law fits of Eq.~\eqref{eq.core_power_law}.
 \item For $J_\perp/J_\parallel \geq 3$, we observe that the coefficients start to oscillate around a slow power law in the accessible window ($k \leq 96$--$180$). For $J_\perp/J_\parallel \geq 6$, it is close to $k^{-1/2}$ (fitted exponents $0.5 \pm 0.1$); at $J_\perp/J_\parallel = 3$ and $4$, $d_k$ decays more slowly [Sec.~\ref{sec.size_pt}, (ii)].
\end{enumerate}
For $J_\perp/J_\parallel = 1, 2$ the large-$k$ decay in the accessible window ($k \leq 100$--$125$) is instead close to $1/k$. This suggests a \emph{core-halo} structure of the zero modes: a core localized as a power law $k^{-\gamma_{\rm core}}$, which beyond a coupling-dependent depth is followed by a slowly decaying \emph{halo}.

\subsection{\texorpdfstring{Averaged Loschmidt amplitude}{Averaged Loschmidt amplitude}} \label{sec.size_GN}
To connect the Loschmidt echo, the Krylov chain, and the energy resolution around the zero modes, we average the Loschmidt \emph{amplitude} with an exponential cutoff at time $T$ (proportional to its Laplace transform), 
\begin{align}
G_N(T) &= \frac{1}{T}\!\int_0^\infty \!\!\! dt\, e^{-t/T} \calL(t) = \bra{\Psi(0)} [\hat{\mathds{1}} \!+\! \Ham^2 T^2]^{-1}\!\ket{\Psi(0)} \notag \\
&= w_0(N) + \sum_{E \neq 0} \frac{\left|\braket{E|\Psi(0)}\right|^2}{1 + E^2 T^2},
\label{eq.GN}
\end{align}
where $\ket{E}$ with energies $E$ are the eigenstates of the Hamiltonian $\Ham$ of the ladder with $N$ spins. Also, $w_0(N) = \sum_{E = 0} \left|\braket{E|\Psi(0)}\right|^2$ is the zero-mode weight $w_0$ of Eq.~\eqref{eq.w0_S} for the ladder with $N$ spins. The second equality uses that $\calL(t)$ is real: the domain wall is an eigenstate of the chiral symmetry, $\hat{\calC}\Ham\hat{\calC} = -\Ham$, so its weights at $E$ and $-E$ are equal. 

Equation \eqref{eq.GN} shows that $G_N(T)$ counts the zero modes fully and the weight at energy $E$ with the factor $(1 + E^2T^2)^{-1}$. Hence, it is the weight of the domain wall within a Lorentzian-weighted energy window of width $1/T$ around $E = 0$. Averaging over a longer time means resolving energies more finely, and $G_N(T)$ decreases to $w_0(N)$ as $T \to \infty$. By the Cauchy--Schwarz inequality (on functions $g(t) = \exp[-t/(2T)]$ and $f(t) = \exp[-t/(2T)] \calL(t)$), we get that the time-averaged Loschmidt echo is at least $G_N(T)^2$: $T^{-1}\int_0^\infty dt \, e^{-t/T}|\calL(t)|^2 \geq G_N(T)^2$. In practice, the two are nearly equal: where we compared them using all eigenstates ($N = 16$ and $20$), they differ by less than $6 \times 10^{-3}$ for $J_\perp \geq 2J_\parallel$. 

In Krylov space, $G_N(T)$ is a continued fraction of the Lanczos coefficients of Eq.~\eqref{eq.Krylov_chain},
\begin{align}
G_N(T) = \cfrac{1}{1 + \cfrac{\beta_2^2 T^2}{1 + \cfrac{\beta_3^2 T^2}{1 + \cfrac{\beta_4^2 T^2}{1 + \dots}}}}.
\label{eq.GN_cf}
\end{align}
Truncating it after $n$ and after $n + 1$ sites of the chain gives an upper and a lower bound on $G_N(T)$ (in the order set by the parity of $n$), which gives us a direct way to compute $G_N(T)$ from the Lanczos coefficients \footnote{The reason is that the tail of the fraction from $\beta_{n+1}^2 T^2$ on multiplies a quantity of the same kind, $G$ of the chain that starts at site $n+1$, which lies between $0$ and $1$; truncating after $n$ or $n+1$ sites replaces it by $0$ or $1$.}. For the infinite ladder, the exactly known Lanczos coefficients bound $G(T)$ from above at all times [upper edge of the grey region in Fig.~\ref{fig:krylov_analysis_deep}(c)], whereas the approximate coefficients behind Fig.~\ref{fig:krylov_analysis_deep}(a) determine it only up to $J_\parallel T \approx 12$ (thick black line).

\subsection{\texorpdfstring{Strong-coupling perturbation theory}{Strong-coupling perturbation theory}} \label{sec.size_pt}
\begin{figure}[t]
\centering
\includegraphics[width=\columnwidth]{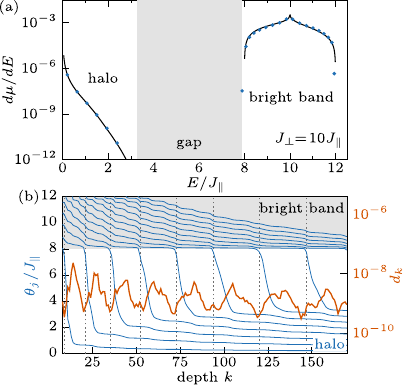}
\caption{\textbf{Core, halo, gap, and bright band at $J_\perp = 10J_\parallel$.} (a) Spectral measure $d\mu/dE$ [Eq.~\eqref{eq.dmu}] of the domain wall at energies $E > 0$ (the weight at $-E$ is the same), from the infinite-ladder Krylov chain cut after $341$ sites (points: weight of each nonzero energy $\theta_j$ divided by the local spacing of the $\theta_j$), and from leading-order perturbation theory (lines): the halo $g^2\rho_{\rm 4f}(E)/E^2$ of Eq.~\eqref{eq.halo_pt} and the bright band $(J_\parallel/2)^2\rho_{\rm 2f}(E - J_\perp)/E^2$, where $\rho_{\rm 2f}$ is the energy distribution of the pair created at the center. Grey: the effective gap. Not shown: the zero mode of the truncated chain, of weight $1/S_k \approx 0.995$. (b) The energies $\theta_j$ against the depth $k$ of the cut (blue), and $d_k$ (orange, right axis). Grey: the bright band of perturbation theory. Each time an energy moves down through the gap into the halo, $d_k$ has a burst: it starts when the energy leaves the bright band (dashed lines) and peaks about when the energy reaches the halo. Further details are given in App.~\ref{app.strong_coupling}.}
\label{fig:halo_data}
\end{figure}

For the $s = 1/2$ XY ladder, perturbation theory in $J_\parallel/J_\perp$ predicts the main features of Fig.~\ref{fig:krylov_analysis_deep}(a):
 \begin{enumerate}[label=(\roman*), itemsep=0mm]
    \item the weight of the \emph{core} within $10^{-5}$ for $J_\perp \geq 6J_\parallel$,
    \item the amplitude of the \emph{halo} within $10\%$ for $J_\perp \geq 6J_\parallel$ and its decay close to $d_k \propto k^{-1/2}$ over the accessible window of $k$, and
    \item the effective gap that makes the halo oscillate. 
 \end{enumerate}
Figure~\ref{fig:halo_data} summarizes this picture at $J_\perp = 10J_\parallel$. Besides the zero mode, the domain wall has weight in a halo around $E = 0$ and in two bands around $E = \pm J_\perp$ (the bright bands of (i) below), separated by a gap [Fig.~\ref{fig:halo_data}(a)]; Figure~\ref{fig:halo_data}(b) shows how the Krylov chain, cut at increasing depth $k$, resolves this spectrum.

\subparagraph{(i).} We use the rung eigenstates \cite{Znidaric2013} described in App.~\ref{app.additional_symmetries_XY_spin_half}: $\ket{O} = \ket{\uparrow\uparrow}$ and $\ket{I} = \ket{\downarrow\downarrow}$ have rung energy zero, and $\ket{T}, \ket{S} = (\ket{\uparrow\downarrow} \pm \ket{\downarrow\uparrow})/\sqrt{2}$ have rung energies $\pm J_\perp/2$, respectively. The domain wall is $\ket{O\dots OI\dots I}$, so all its rungs have zero rung energy. The leg coupling acts on it only at its center, where it turns the neighboring $OI$ rungs into a pair of $TT$ or $SS$ rungs with rung energy $\pm J_\perp$. Moving along the ladder, these pairs form two bands, $J_\perp - 2J_\parallel \lesssim |E| \lesssim J_\perp + 2J_\parallel$, which we call bright because the domain wall couples to them directly [Fig.~\ref{fig:halo_data}(a)]. The Krylov chain, therefore, starts with $\beta_2^2 = J_\parallel^2/2$ and $\beta_3^2 = J_\perp^2 + J_\parallel^2$. Since the domain wall has zero rung energy, $\Ham_\perp\ket{\Psi(0)} = 0$, and $\beta_2$ contains no $J_\perp$. The rung energy $\pm J_\perp$ of the pair cannot enter as an onsite term, which the chiral symmetry forbids [Eq.~\eqref{eq.Krylov_chain}]; instead, it links $\ket{TT} - \ket{SS}$ to $\ket{TT} + \ket{SS}$ with amplitude $J_\perp$ and so enters $\beta_3$, while the hops of the pair and its annihilation on the $IO$ bond contribute $J_\parallel^2$. In the same way, the chain over the next few steps continues with $\beta_{2n} = \calO(J_\parallel)$, links between pairs made by the leg coupling, and $\beta_{2n+1} \simeq J_\perp$, links within a pair made by the rung coupling. Each step, thus, multiplies $d_k$ by a factor of order $(J_\parallel/J_\perp)^2$, so that $d_k \sim (J_\parallel/J_\perp)^{2k}$ (App.~\ref{app.strong_coupling}). This is why the core steepens as $J_\perp/J_\parallel$ grows [Fig.~\ref{fig:krylov_analysis_core}]. Its weight,
\begin{align}
w_{\rm core} = 1 - \frac{1}{2}\Big(\frac{J_\parallel}{J_\perp}\Big)^{2} - \frac{1}{4}\Big(\frac{J_\parallel}{J_\perp}\Big)^{4} + \calO\bigg[\Big(\frac{J_\parallel}{J_\perp}\Big)^{6}\bigg],
\label{eq.w_core}
\end{align}
agrees with the exact infinite-ladder chain to $10^{-5}$ for $J_\perp \geq 6J_\parallel$.

\subparagraph{(ii).} Next, we describe the halo of the zero mode. It originates from the low-energy tail of the spectral measure of the domain wall,
\begin{align}
\frac{d\mu}{dE} = \sum_{E'} \left|\braket{E'|\Psi(0)}\right|^2 \delta(E - E'),
\label{eq.dmu}
\end{align}
where the sum runs over the eigenstates $\ket{E'}$ of $\Ham$, so that $\mu(E)$ is the weight of the domain wall on eigenstates with energies below $E$. It determines the Loschmidt amplitude, $\calL(t) = \int dE\, (d\mu/dE)\, e^{-iEt}$, contains the zero modes as $w_0\,\delta(E)$, and is even in $E$ by the chiral symmetry. For the infinite ladder, we describe its part at $E \neq 0$ by a continuous density.

Perturbation theory in $\Ham_\parallel$ gives this tail. A configuration with one $T$ and one $S$ rung has zero rung energy, but it is \emph{odd} under the exchange of the two legs ($\hat{\sigma}_h$), whereas the domain wall is \emph{even}. The first zero-energy configurations that the domain wall reaches, therefore, contain two $T$ and two $S$ rungs, $(\ket{\dots OTSSTI\dots} - \ket{\dots OSTTSI\dots})/\sqrt{2}$. It reaches them at \emph{fourth} order, with the effective coupling $g = \sqrt{2} J_\parallel^4/(8J_\perp^3)$. These four rungs cannot pass each other, so they move along the ladder as four free fermions with hopping $J_\parallel/2$, started on adjacent sites. Their energy distribution is close to a Gaussian of width $J_\parallel/\sqrt{2}$, $\rho_{\rm 4f}(E) \simeq \rho_{\rm 4f}(0)\, e^{-E^2/J_\parallel^2}$ with $\rho_{\rm 4f}(0) = 0.572/J_\parallel$ (App.~\ref{app.strong_coupling}). To second order in $g$, the domain wall thus acquires the tail
\begin{align}
\frac{d\mu}{dE} &\simeq \frac{g^2}{E^2} \rho_{\rm 4f}(E) \simeq \frac{C}{E^2} e^{-E^2/J_\parallel^2},
\label{eq.halo_pt}
\end{align}
with $C = g^2\rho_{\rm 4f}(0) = 0.0179\, J_\parallel (J_\parallel/J_\perp)^6$ [Eq.~\eqref{eq.C_app}]. Without adjustable parameters, this reproduces the measured $C$ to within $10\%$ for $J_\perp \geq 6J_\parallel$ [Fig.~\ref{fig:halo_data}(a)], and to within $33\%$ at $J_\perp = 3J_\parallel$, where higher orders matter. Equation~\eqref{eq.halo_pt} holds for $E_c \ll |E| \lesssim J_\parallel$; below $E_c$ ($\approx 0.01 J_\parallel$ at $J_\perp = 3J_\parallel$), where $\int dE\, C/E^2$ would diverge, higher orders take over.

This tail lowers $G_N(T)$. After the fast initial decay, $J_\parallel T \gg 1$, $G_N(T)$ starts from the core weight $w_{\rm core}$ of Eq.~\eqref{eq.w_core}, and Eq.~\eqref{eq.GN} gives
\begin{align}
\!\!G_N(T) \simeq w_{\rm core} \!-\!\! \int \! dE \frac{d\mu}{dE} \Big[1 \!-\! \frac{1}{1 \!+\! E^2T^2}\Big] \simeq w_{\rm core} \!-\! \pi C T,\!\!\!
\label{eq.halo_linear}
\end{align}
where the integral runs over the halo tail. At $J_\perp = 3J_\parallel$, this holds up to $J_\parallel T \approx 100$, beyond which Eq.~\eqref{eq.halo_pt} no longer applies.

The Krylov chain resolves this tail step by step. Cut after $2k+1$ sites, it has one zero-energy state, which carries the weight $1/S_k$ of the domain wall, and nonzero energies $\pm\theta_j$ [Fig.~\ref{fig:halo_data}(b)], which carry the rest and sample $d\mu/dE$ with the spacing $2\theta_1(k)$. Where $E^2\,d\mu/dE \simeq C$, they are equally spaced, $\theta_j = (2j-1)\,\theta_1(k)$, each pair carries the weight $4C\theta_1/\theta_j^2$, and summing over $j$ gives (App.~\ref{app.strong_coupling})
\begin{align}
\frac{1}{S_k} \simeq w_{\rm core} - \frac{\pi C\, t_k}{2},
\label{eq.quadrature}
\end{align}
with $t_k = \pi/\theta_1(k)$. The chain cut at depth $k$ thus reproduces Eq.~\eqref{eq.halo_linear} at $T = t_k/2$, $G(t_k/2) \approx 1/S_k$, and the infinite-ladder chains follow this linear law within the uncertainty of $C$ for $J_\perp/J_\parallel = 3$, $4$, and $6$. Deeper in the chain, the zero mode thus gains, on average, the weights $d_k \simeq (\pi C/2)\,S_k^2\, \partial_k t_k$, which form the halo of Fig.~\ref{fig:krylov_analysis_deep}(a). Using linearly growing $\beta_n^2$, one expects $t_k \propto \sqrt{k}$ and hence $d_k \propto k^{-1/2}$ at large $k$. Within the accessible window, this holds for $J_\perp \gtrsim 6J_\parallel$, whereas at $J_\perp = 3J_\parallel$ and $4J_\parallel$, $t_k$ still grows faster and $d_k$ decays more slowly (App.~\ref{app.strong_coupling}).

This picture has clear limits. At leading order, it fixes only the first six Lanczos coefficients ($\beta_8^2 \approx 15$--$40\,J_\parallel^2$ is no longer of order $J_\parallel^2$), and the linear law of Eq.~\eqref{eq.halo_linear} holds only at strong rung coupling and for limited times. Later times, and with them $w_0$ of large ladders, lie beyond it.

\subparagraph{(iii).} 
The origin of the oscillations in Fig.~\ref{fig:krylov_analysis_deep}(a) and the \emph{switching} observed in Fig.~\ref{fig:krylov_analysis_deep}(b) can now also be understood. For $J_\perp \geq 3J_\parallel$, an effective energy gap in which the domain wall contains \emph{almost no} weight (only the small Gaussian tail of the halo) separates the halo from the bright bands [grey in Fig.~\ref{fig:halo_data}(a)]. In the halo, the energies $\theta_j$ of the truncated chain are spaced by $2\theta_1 = 2\pi/t_k$, so about $E_g t_k/(2\pi)$ of them lie below an energy $E_g$ inside the gap. As $t_k$ grows with depth, the halo thus needs one more energy each time $t_k$ grows by $2\pi/E_g$. Since the chain cut at depth $k$ has only $k$ positive energies, this energy must come from a bright band: one of them moves down through the gap [blue lines in Fig.~\ref{fig:halo_data}(b)], which gives a burst of $d_k$ [the sudden increases in $d_k$ in Figs.~\ref{fig:krylov_analysis_deep}(a) and \ref{fig:halo_data}(b)], and a switch in the staggering of $\beta_n$ [Fig.~\ref{fig:krylov_analysis_deep}(b)]. The bursts thus recur at roughly equal steps $\Delta t \approx 2\pi/E_g$ of $t_k$, with $2\pi/\Delta t$ inside the gap ($J_\parallel\Delta t \simeq 7.4$, $3.9$, $2.4$ for $J_\perp/J_\parallel = 3$, $4$, $6$). For $J_\perp \leq 2J_\parallel$, the bright bands reach $E = 0$, and $d_k$ does not oscillate.

\subsection{\texorpdfstring{Thermodynamic limit at long times}{Thermodynamic limit at long times}} \label{sec.size_tdl}

With $G_N(T)$, the size dependence can be followed directly in time [Fig.~\ref{fig:krylov_analysis_deep}(c)]. At $J_\perp = 3J_\parallel$, $G_N(T)$ for $N = 28$, $32$, and $36$ agree to $4 \times 10^{-4}$ up to $J_\parallel T = 500$, while smaller ladders leave this common curve one by one, each saturating at its own $w_0(N)$. Up to this time, the thermodynamic limit can thus be read off directly, without extrapolation in $N$. The common curve follows the halo law $w_{\rm core} - \pi C T$ of Eq.~\eqref{eq.halo_linear} up to $J_\parallel T \approx 100$, where $N = 28$--$36$ still agree, so its end is not a finite-size effect. It then decreases more slowly, but it has not stopped: it still loses about $0.01$ per decade of $T$. Figure~\ref{fig:couplings} in App.~\ref{app.couplings} shows the same at $J_\perp = J_\parallel$, $2J_\parallel$, and $4J_\parallel$.

To understand $G_N(T)$ for longer times, we derive rigorous upper and lower bounds [grey region in Fig.~\ref{fig:krylov_analysis_deep}(c)]. The upper bound is the truncated continued fraction discussed below Eq.~\eqref{eq.GN_cf}; since $w_0(N) \leq G_N(T)$ by Eq.~\eqref{eq.GN}, it bounds $w_0$ as well. To get the lower bound, it is useful to rewrite $G_N(T)$ as a minimum. In particular, since $\hat{A} = \hat{\mathds{1}} + T^2\Ham^2$ is strictly positive,
\begin{align}
\frac{1}{G_N(T)} = \min_{\ket{\phi}:\, \braket{\Psi(0)|\phi} = 1} \bra{\phi}\hat{\mathds{1}} + T^2\Ham^2\ket{\phi},
\label{eq.GN_min}
\end{align}
where $\ket{\phi}$ is not normalized; only its overlap with the domain wall is fixed to unity \footnote{This follows from the Cauchy--Schwarz inequality for $\ket{\varphi_1} = \hat{A}^{-1/2}\ket{\Psi(0)}$ and $\ket{\varphi_2} = \hat{A}^{1/2}\ket{\phi}$: $1 = |\braket{\Psi(0)|\phi}|^2 = |\braket{\varphi_1|\varphi_2}|^2 \leq \braket{\varphi_1|\varphi_1}\braket{\varphi_2|\varphi_2} = G_N(T)\bra{\phi}\hat{A}\ket{\phi}$, since $\braket{\varphi_1|\varphi_1} = \bra{\Psi(0)}\hat{A}^{-1}\ket{\Psi(0)} = G_N(T)$ by Eq.~\eqref{eq.GN}. Equality holds for $\ket{\phi_*} = \hat{A}^{-1}\ket{\Psi(0)}/G_N(T)$.}. Inserting $\ket{\phi} = \ket{\psi}/\braket{\Psi(0)|\psi}$ in Eq.~\eqref{eq.GN_min} for any normalized state $\ket{\psi}$, thus, gives
\begin{align}
G_N(T) \geq \frac{\left|\braket{\Psi(0)|\psi}\right|^2}{1 + \epsilon^2 T^2}, \quad \epsilon^2 = \bra{\psi}\Ham^2\ket{\psi},
\label{eq.cluster_bound}
\end{align}
where $\epsilon$ is the root-mean-square energy of $\ket{\psi}$. A good trial state thus overlaps strongly with the domain wall and has a small energy. We take $\ket{\psi}$ on a window of $N_w$ spins around the domain wall, with the polarized background of the domain wall outside. Since $\Ham$ annihilates this background, $\epsilon$, including the hops out of the window, is the same for every $N > N_w$ and for the infinite ladder (and smaller for $N = N_w$), so one bound holds for all $N \geq N_w$. Trial states on windows of up to $N_w = 192$ spins, mainly matrix-product states~\cite{Schollwock2011}, whose overlap and energy are evaluated exactly (App.~\ref{app.trial_states}), give $G_N(T) \geq 0.83$, $0.71$, $0.58$, $0.49$, and $0.17$ at $J_\parallel T = 10^3$, $10^4$, $10^5$, $3 \times 10^5$, and $10^6$ for $J_\perp = 3J_\parallel$, every $N \geq 192$, and the infinite ladder [red line in Fig.~\ref{fig:krylov_analysis_deep}(c)].  

The averaged echo is at least the square of these numbers. At $J_\perp = 3J_\parallel$, the memory of the domain wall in the thermodynamic limit thus survives at least up to $J_\parallel T = 10^6$, more than three orders of magnitude beyond the $J_\parallel T = 500$ up to which the finite ladders agree. Since $\epsilon > 0$, the bounds vanish as $T \to \infty$ and cannot decide whether $w_0$ stays finite at infinite time. Longer times are costly because the optimal state approaches the zero-mode projection of a finite ladder, $\hat{P}_0\ket{\Psi(0)}$, whose Schmidt spectrum (the weights of its Schmidt decomposition across the domain wall) has a long tail of small values that the trial state must reproduce (App.~\ref{app.trial_states}): at $J_\perp = 3J_\parallel$, $\epsilon \approx 10^{-6} J_\parallel$ requires keeping Schmidt weights down to about $10^{-12}$, which on ladders of $6$--$10$ rungs is $80$--$99\%$ of all of them.

\section{Conclusions and outlook} \label{sec.conclusions}
In this Article, we have shown that \emph{chiral symmetries} [principle (P1)] combined with \emph{structured mobility} [principle (P2)] of certain initial states lead to nonergodic dynamics of those states. We demonstrated this phenomenon in three families of spin models: Hamiltonian spin-$s$ ladders consisting of (1) XY models on square lattices and (2) scalar chiral models on triangular lattices, as well as (3) the XY models in Floquet circuits. 

First, we rigorously showed that these models support macroscopically many zero modes ($(2s+1)^{N/2}$ for system size $N$) protected by chiral symmetries $\hat{\calC}_\square, \hat{\calC}_\triangle$. They realize structured mobility in Krylov space up to a high depth. 

Second, we demonstrated numerically for finite ladders that both global and local observables, in the form of the Loschmidt amplitude $\calL(t) =\braket{\Psi(0)|\Psi(t)}$ and the local magnetization $m^z(x,t)$, show clear and unambiguous signatures of nonergodicity. In particular, in certain parameter regimes of the investigated models, the many-body systems retain an order-one memory of the initial state, signaled by $\calL(t) \sim \calO(1)$ and a non-homogeneous magnetization profile $m^z(x,t)$. 

Third, we demonstrated that besides the special zero mode subspace, the models are \emph{generic}, in that they show standard spectral signatures of quantum chaos. The long-time memory of the domain wall is, therefore, carried predominantly by the zero-mode subspace. 

Fourth, we showed that the behavior is robust towards disorder. In the case of the XY models, this disorder can even be local on each rung of the ladder, whereas the scalar chiral models require the disorder to respect inversion symmetry. 

Fifth, we gave an in-depth system size analysis, which demonstrates that the nonergodic dynamics is robust to increasing the system size and going to longer times. This was done through direct numerical simulations, an analysis of the dynamics in Krylov space, perturbation theory, and rigorous lower bounds from variational states. The latter prove that the effect persists in the thermodynamic limit at least up to very long times.

All in all, this establishes \emph{chiral pinning} as a general mechanism by which quantum many-body spin models evade thermalization up to large system sizes and long times.
It raises several questions. Can chiral pinning occur without $U(1)$ or other conservation laws, in two and more dimensions, and in fermionic systems? How do the slow dynamics change when the chiral symmetries are weakly broken, which, as for perturbed quantum many-body scars~\cite{Lin2020}, should leave long-lived but finite memory? The XY ladders and circuits studied here are native to superconducting qubit processors~\cite{Roushan2017,Ye2019,Zhiguang2019,Morvan2022,Karamlou2024} and to Rydberg-atom arrays with dipolar XY interactions~\cite{Chen2023}, so we expect chiral pinning to be observable experimentally. Finally, chiral pinning invites a quantum-information perspective: how much information can be stored in the zero-mode subspace by different initial states, how entanglement and other quantum resources evolve, which projected ensembles the dynamics generates~\cite{Cotler2023,HoChoi2022,Choi2023}, and how stable they are in the presence of errors~\cite{Yu2025}. There is some evidence that anticommuting symmetries can prevent or modify deep thermalization in constrained models, which raises the question of what happens without constraints, as here~\cite{Bhore2023}.

\begin{acknowledgments}
The authors thank Dominik S. Wild, Toma{\v{z}} Prosen, Marko {\v{Z}}nidari{\v{c}} and Claudio Verdozzi for stimulating input. K.K.N. acknowledges support from the Carlsberg Foundation through a Carlsberg Reintegration Fellowship (Grant No. CF24-1214). P.K. acknowledges funding from the European Union’s Horizon Europe research and innovation programme under the Marie Skłodowska-Curie grant agreement No. 101200860 (FAQ-QuantuM2D) and the Slovenian Research and Innovation Agency (ARIS) through grant J1-70061.
\end{acknowledgments} 

\emph{AI use disclosure.--} Large language models (Claude, ChatGPT/Codex, Gemini) were used to write and test numerical codes, to run and analyze calculations, and to draft and edit parts of the text. All results were checked by the authors; the lower bounds were verified by programs independent of the solvers.

\bibliographystyle{apsrev4-2}
\bibliography{bibliography}

\appendix
\section*{Appendices}
Appendices~\ref{sec.equivalent_models} and \ref{app.dressed_models} show that the nonergodic dynamics does not rely on the precise XY form of Eq.~\eqref{eq.XY_models}. Appendices~\ref{app.Hilbert_space_dimension}--\ref{app.GOE_prediction} give the counting and symmetry results used in Secs.~\ref{sec.spin_lattice_models}--\ref{sec.numerical_results}: the Hilbert space dimension at fixed magnetization (App.~\ref{app.Hilbert_space_dimension}), the zero modes protected by the sublattice symmetry (App.~\ref{app.sublattice_symmetry_bound}), the additional symmetries of the spin-$1/2$ XY ladder (App.~\ref{app.additional_symmetries_XY_spin_half}), and the GOE prediction for the adjacent gap distribution (App.~\ref{app.GOE_prediction}). Appendices~\ref{app.trial_states}--\ref{app.couplings} support Sec.~\ref{subsec.system_size} with the trial states of the variational bound, the strong-coupling perturbation theory, and the averaged Loschmidt echo at other couplings, and App.~\ref{sec.chebyshev} describes the Chebyshev method used for the Hamiltonian dynamics.

\section{Equivalent models} \label{sec.equivalent_models}
In this Appendix, we briefly touch upon unitarily equivalent models to the XY spin-$s$ models in Eq.~\eqref{eq.XY_models}. Consider, therefore, the class of models
\begin{equation}
\!\!\Ham  = \sum_{\substack{\bi \in \calE,\\ \bj\in \calO}} \!J_{\bi\bj}\! \begin{bmatrix} \hat{S}^x_\bi & \hat{S}^y_\bi \end{bmatrix} M_{\bi\bj} \begin{bmatrix} \hat{S}^x_\bj \\ \hat{S}^y_\bj \end{bmatrix}. 
\label{eq.XY_model_rotations}
\end{equation}
This Hamiltonian is related to the XY model in Eq.~\eqref{eq.XY_models} by a unitary transformation provided that $M_{\bi\bj} = M$ is the same orthogonal matrix, $M^T M = \mathds{1}$, on all bonds (for $\det M = 1$, the transformation rotates the spins on one sublattice about the $z$ axis; for $\det M = -1$, it is combined with a $\pi$-rotation about the $x$ axis). Some notable examples beyond the XX $+$ YY model in Eq.~\eqref{eq.XY_models} have local terms in the form of XY $+$ YX, XY $-$ YX, and finally XX $-$ YY. The latter one corresponds to a $\pi$-rotation around the spin-$x$ on all even sites, whereby $S^y_\bi \to -S^y_\bi$ and $S^z_\bi \to -S^z_\bi$, so that
\begin{equation}
\!\!\Ham  = \sum_{\substack{\bi \in \calE,\\ \bj\in \calO}} \!\frac{J_{\bi\bj}}{2} \left[\hat{S}^+_\bi \hat{S}^+_\bj + \hat{S}^-_\bi \hat{S}^-_\bj\right]. 
\label{eq.XX_minus_YY}
\end{equation}
This also translates ferromagnetic domains into \emph{anti}ferromagnetic domains, showing that the magnetic domain wall stability found for the symmetric $XY$ model in Eq.~\eqref{eq.XY_models} can equally well be found for antiferromagnetic initial states for the unitarily equivalent model in Eq.~\eqref{eq.XX_minus_YY}.

\section{Dressed models} \label{app.dressed_models}
In this Appendix, we demonstrate that the precise XY structure in Eq.~\eqref{eq.XY_models} is not essential to get nonergodic behavior. In particular, the symmetries entering $\hat{\calC}_\square = \hat{\calX}\hat{\calI}\hat{\calS}$ allow for more complex local structures, including ones where the sign of the $XY$ coupling is determined by the $z$-projections of two other spins, akin to the scalar chiral model.

\begin{figure}[th!]
    \centering
    \includegraphics[width=1.0\linewidth]{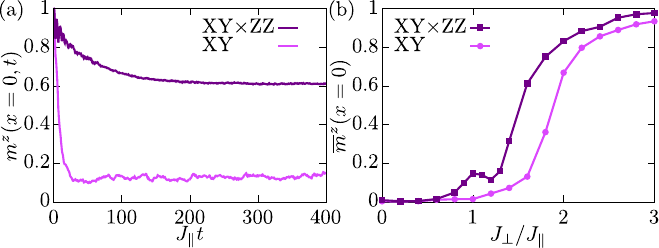}
    \vspace{-0.5cm}
    \caption{\textbf{Dressed XY models.} Comparison between the dressed XY model for spin-1 (XY$\times$ZZ, see Eq.~\eqref{eq.XX_ZZ}) and the nearest-neighbor XY model. (a) Magnetization dynamics on the left edge for $J_\perp = 1.6 J_\parallel$. (b) Temporal average of the magnetization on the left edge vs. $J_\perp/J_\parallel$. The initial state is $\ket{\Psi(0)} = \ket{\substack{\redbullet \cdots \redbullet \bluebullet \cdots  \bluebullet \\ \redbullet \cdots \redbullet \bluebullet \cdots  \bluebullet}}$. We consider $N = 20$ spins.}
    \label{fig:XXZZ_vs_XX}
    \vspace{-0.25cm}
\end{figure}

As an example, consider the following modified XY models on $N = N_x \times 2$ spin ladders with Hamiltonian $\Ham = \Ham_\perp + \Ham_\parallel$. The rung and leg couplings are, respectively,
\begin{align}
\Ham_\perp &= J_\perp \sum_{\braket{\bi, \bj}_\perp} \left[\hat{S}^x_\bi \hat{S}^x_\bj + \hat{S}^y_\bi \hat{S}^y_\bj\right], \nn \\
\Ham_\parallel &= \frac{J_\parallel}{s^2} \sum_{\braket{\bi,\bj}_\parallel} \left[\hat{S}^x_\bi \hat{S}^x_\bj + \hat{S}^y_\bi \hat{S}^y_\bj\right] \hat{S}^z_{\tilde{\bi}}\hat{S}^z_{\tilde{\bj}}.  
\label{eq.XX_ZZ}
\end{align}
$\Ham_\perp$, thus, retains the exact same form as in Eq.~\eqref{eq.XY_models} and includes only nearest neighbor couplings. The leg couplings in $\Ham_\parallel$, however, modify the magnitude and sign of the nearest neighbor XY coupling (within the square brackets) by the ZZ interaction of the spins in the opposite leg. Note that $\tilde{\bi}$ is in the same rung but opposite leg of $\bi$. This modified model retains the same symmetries as the XY models in Eq.~\eqref{eq.XY_models}, and thereby also the zero-mode degeneracy of $\dim(E = 0) \geq d_s^{N/2}$ in the $S^z = 0$ sector. For spin $s = 1/2$, Eq.~\eqref{eq.XX_ZZ} is unitarily equivalent to the standard nearest neighbor XY model, connected by the controlled-$Z$ type transformation
\begin{align}
\hat{U} = \prod_{x = 0}^{N_x - 1} \exp\left[i\pi \hat{S}^z_{(x,0)}\hat{S}^z_{(x,1)} \right]. 
\end{align}
For higher spin ($s \geq 1$), Eq.~\eqref{eq.XX_ZZ} defines a distinct dressed model, which suppresses the leg coupling when the spins on the opposite leg are not maximal. In Fig.~\ref{fig:XXZZ_vs_XX}, we compare this dressed XY model to the standard nearest neighbor XY model. We find that the dynamical suppression of the leg coupling through the ZZ term leads to an enhancement of the nonergodic behavior. This is exemplified in Fig.~\ref{fig:XXZZ_vs_XX}(a), where the magnetization dynamics on the left edge of the ladder is shown for $J_\perp = 1.6 J_\parallel$, revealing a much larger plateau for the dressed model. Indeed, Fig.~\ref{fig:XXZZ_vs_XX}(b) reveals that the critical value of the rung coupling is decreased from $J_\perp^c \simeq 2 J_\parallel$ for the XY model to $J_\perp^c \simeq 1.5 J_\parallel$ for the dressed model.

\section{Hilbert space dimension at fixed magnetization} \label{app.Hilbert_space_dimension}
Here we describe how to calculate the Hilbert space dimension at fixed magnetization for general spin-$s$ from a generating function and detail its asymptotic scaling with system size. 

The Hilbert space dimension may be compactly described by a generating function. This is most easily understood by describing the system in terms of bosons with local occupation number $\hat{n}_\bi = s - \hat{S}^z_\bi$ constrained to $\{0,1,\dots,2s\}$. This turns the problem of tracking the total magnetization into one of tracking the total number of bosons on the lattice via the relation $N_b = s N - S^z$. The total number of states at fixed magnetization $S^z$ is, thus, $\dim(\calH^s_{S^z}) = \sum_{\{n_\bi\}} \delta_{\sum_\bi n_\bi, N_b}$, where the sum runs over all possible configurations of $n_\bi$ on the entire lattice. To express this in terms of a generating function, we introduce the formal variable $z$, whose power is equal to the number of bosons, $N_b = \sum_\bi n_\bi$. Hence, we let
\begin{align}
G_s(z,N) &= \sum_{\{n_\bi\}} z^{\sum_\bi n_\bi} = \sum_{\{n_\bi\}} \prod_\bi z^{n_\bi}  \notag \\
&= \prod_\bi \sum_{n_\bi = 0}^{2s} z^{n_\bi} = [g_s(z)]^N,
\end{align}
where 
\begin{align}
g_s(z) = z^0 + z^1 + \cdots + z^{2s} = \frac{1-z^{2s + 1}}{1 - z},
\label{eq.generating_function}
\end{align}
tracks all the possible configurations on a single site. The sought Hilbert space dimension at fixed magnetization is, then, obtained as the $N_b$'th coefficient of $G_s(z,N)$
\begin{align}
\dim(\calH^s_{S^z}) = [z^{N_b}] G_s(z,N).\!\!
\label{eq.dimensionality_1}
\end{align}
Here, $[z^n] f(z)$ denotes the coefficient $c_n$ of $z^n$ in $f(z) = \sum_n c_n z^n$. By definition, these are the so-called extended binomial coefficients $\binom{N}{n}^{\!(2s)}$. Explicitly, these are defined through $(1 + z + z^2+\dots+z^q)^n = \sum_{l = 0}^{nq}  \binom{n}{l}^{\!(q)} z^l$ \cite{Neuschel2014}.

By a double binomial expansion on the product $G_s(z,N)= (1-z^{2s + 1})^N (1 - z)^{-N}$, we find the explicit result
\begin{align}
\!\!\!\!\dim(\calH^s_{S^z}) &= \binom{N}{N_b}^{\!\!(2s)} \nn \\
&=\sum_{k = 0}^{\lfloor \frac{N_b}{d_s}\rfloor} (-1)^k \binom{N}{k} \binom{N \!-\! 1 \!+\! N_b \!-\! d_s k}{N \!-\! 1},\!\!
\label{eq.dim_Sz_exact}
\end{align}
with $d_s = 2s+1$ the local Hilbert space dimension. Finally, Ref.~\cite{Neuschel2014} provides the asymptotic behavior of the extended binomial coefficients, by which
\begin{align}
\dim(\calH^s_{S^z}) \sim \frac{d_s^N}{\sqrt{2\pi \sigma^2(s,N)}} \exp\left[-\frac{(S^z)^2}{2\sigma^2(s,N)}\right],
\label{eq.dim_H_asymptote}
\end{align}
with the standard deviation $\sigma(s,N) =\sqrt{s(s+1)N/3}$. This is the central limit theorem for $S^z$, a sum of $N$ independent spins with variance $s(s+1)/3$ each. It is accurate for $|S^z|$ of the order of $\sigma(s,N) \propto \sqrt{N}$ and fails for $|S^z| \sim N$. The dimensionality of the zero magnetization sector, $S^z = 0$, thus scales as $d_s^N/\sqrt{N}$.

\begin{figure}[t!]
\centering
\includegraphics[width=1\linewidth]{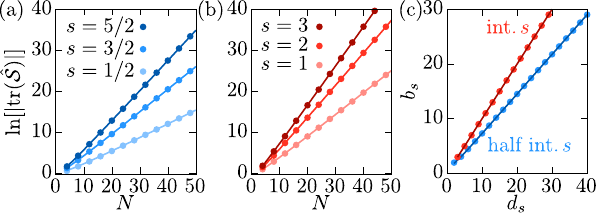}
\vspace{-0.75cm}
\caption{The logarithm of the exact zero mode lower bound in Eq.~\eqref{eq.tr_S} for half-integer spin (a) and integer spin (b) and total magnetization $S^z = 0$. Shown for $N$ divisible by $4$; for half-integer $s$, the trace vanishes otherwise. Solid lines are the corresponding asymptotics in Eqs.~\eqref{eq.lower_bound_asymptote_halfinteger_s} and \eqref{eq.lower_bound_asymptote_integer_s}, showing remarkable agreement for all $N$. (c) In all cases, the lower bound increases as $\sim b_s^{N/2}/\sqrt{N}$. For integer $s$ (red dots), the base is exactly $b_s = d_s = 2s + 1$ (red line), whereas for half-integer $s$ (blue dots), the base approximately follows Eq.~\eqref{eq.b_s_half_integer_s} (blue line) with a linear behavior $b_s \to 0.7246 d_s $ for $d_s \gg 1$.}
\vspace{0.25cm}
\label{fig:E0_dim_sublattice_sym}
\end{figure}

\section{Zero mode degeneracy from the sublattice symmetry in the XY model} \label{app.sublattice_symmetry_bound}
In this Appendix, we calculate the number of zero modes protected by the sublattice symmetry $\hat{\calS}$ in Eq.~\eqref{eq.sublattice_symmetry} of the spin-$s$ XY model. This gives a lower bound $d_{E = 0}(S^z) \geq |{\rm tr}_{S^z}(\hat{\calS})|$, even when spatial inversion symmetry is broken. 

We, thus, want to calculate ${\rm tr}_{S^z}(\hat{\calS})$ for total magnetization $S^z$. This can be done in analogy to the calculation of $\dim(\calH^s_{S^z})$ above. Indeed, $\hat{\calS} = \prod_{\bi \in \calE} \exp[i\pi (s - \hat{S}^z_\bi) ]  = \prod_{\bi \in \calE} (-1)^{\hat{n}_\bi}$ simply tracks the parity of the number of bosons on all the even sites. It follows that the generating function to calculate this trace is
\begin{align}
\calG_s(z,N) &= \sum_{\{n_\bi\}} \left[\prod_{\bi \in \calE} (-1)^{\hat{n}_\bi} \right] z^{\sum_\bi n_\bi} \notag \\
&= \prod_{\bi\in\calE}\left[ \sum_{n_\bi = 0}^{2s} (-1)^{n_\bi} z^{n_\bi}\right] \prod_{\bi\in\calO}\left[ \sum_{n_\bi = 0}^{2s} z^{n_\bi}\right] \notag \\ 
&= [g_s(-z)]^{N_\calE}  [g_s(z)]^{N_\calO},
\end{align}
where $N_\calE$ ($N_\calO$) is the number of even (odd) sites in the lattice. As a result, 
\begin{align} \label{eq.tr_S}
\! {\rm tr}_{S^z}(\hat{\calS}) &= [z^{N_b}] \, \calG_s(z,N) \nn \\
&= \sum_{k \geq 0} (-1)^k \binom{N_\calE}{k}^{\!\!(2s)}\! \binom{N_\calO}{N_b \!-\! k}^{\!\!(2s)}\!, \!
\end{align}
where $\binom{n}{l}^{\!(q)}$ is again the extended binomial coefficient and $N_b = sN - S^z$, as in App.~\ref{app.Hilbert_space_dimension}. To get to the lower expression in Eq.~\eqref{eq.tr_S}, we multiply $[g_s(-z)]^{N_\calE} = \sum_{l = 0}^{2s N_\calE} \binom{N_\calE}{l}^{\!(2s)} (-z)^l$ and $[g_s(z)]^{N_\calO} = \sum_{j = 0}^{2s N_\calO} \binom{N_\calO}{j}^{\!(2s)} z^j$, and extract the $N_b$'th coefficient. 

This, however, does not explicitly give us how the number of protected zero modes scales with system size. To this end, we now derive the explicit scaling of $|{\rm tr}_{S^z}(\hat{\calS})|$ with system size for $S^z = 0$ and even $N$ (the relevant case for the XY ladder considered in the main text). Since each rung of the ladder has one site of each sublattice, $N_\calO = N_\calE = N/2$, and 
\begin{align}
&\calG_s(z, N) = [g_s(-z) g_s(z)]^{N/2} \nonumber \\
&= \left\{\begin{matrix} 
(1-z^2)^{-N/2}(1-z^{d_s})^N, \;\; s = 1/2, 3/2 \dots \\
(1-z^2)^{-N/2}(1-z^{2d_s})^{N/2}, \;\; s = 1, 2 \dots
\end{matrix}\right.,
\end{align}
using Eq.~\eqref{eq.generating_function} with $d_s = 2s + 1$. In the lower case of integer-valued $s$, this can be recast as 
\begin{align}
\calG_s(z, N) &= \left[\sum_{l = 0}^{2s} z^{2l}\right]^{N/2} = \sum_{l = 0}^{Ns} \binom{N/2}{l}^{\!(2s)} z^{2l}.
\end{align}
Therefore, for integer $s$, only even $N_b$ give a nonzero trace of $\hat{\calS}$. For these,
\begin{align}
{\rm tr}_{S^z}(\hat{\calS}) &= [z^{N_b}] \calG_s(z, N) = \binom{N/2}{N_b/2}^{\!(2s)} \nn \\
&\sim \frac{d_s^{N/2}}{\sqrt{2\pi \sigma^2(s,N/2)}} \exp\left[-\frac{(S^z/2)^2}{2\sigma^2(s,N/2)}\right],
\label{eq.lower_bound_asymptote_integer_s}
\end{align}
using Eq.~\eqref{eq.dim_H_asymptote} by replacing $N\to N/2, S^z = Ns - N_b \to (Ns - N_b)/2 = S^z/2$. Hence, $|{\rm tr}_{S^z = 0}(\hat{\calS})| \sim d_s^{N/2}/\sqrt{N}$.

For $s = 1/2$, $\calG_{1/2}(z,N) = (1-z^2)^{N/2}$, so that ${\rm tr}_{S^z = 0}(\hat{\calS}) = (-1)^{N/4}\binom{N/2}{N/4} \simeq (-1)^{N/4}\, 2^{N/2}/\sqrt{\pi N/4}$ for $N$ divisible by $4$, and zero otherwise. For general half-integer $s$, there is no such simplification. Instead, we use a combination of Cauchy's residue theorem and the saddle-point method. Explicitly, we utilize that
\begin{align}
{\rm tr}_{S^z}(\hat{\calS}) &= [z^{N_b}] \calG_s(z, N) = \frac{1}{2\pi i}\oint_{C} dz \frac{\calG_s(z, N)}{z^{N_b+1}}.
\end{align}
Here, $C$ is any contour that encloses the origin. For simplicity, we choose $C$ to be the unit circle: $z = e^{i\theta}$ with $\theta\in(-\pi,\pi)$. For $S^z = 0$, such that $N_b = s N$, this yields
\begin{align}
{\rm tr}_{S^z = 0}(\hat{\calS}) &= (-1)^{N/4}\int_{-\pi}^{\pi} \frac{d\theta}{2\pi} \,  \left[ 2 \psi_s(\theta)\right]^{N/2} \notag \\
&= (-1)^{N/4}\int_{-\pi}^{\pi} \frac{d\theta}{2\pi} \,  \exp\left[\frac{N}{2} \varphi_s(\theta)\right],
\end{align}
with $\psi_s(\theta) = \sin^2(d_s \theta/2)/\sin(\theta)$, 
$\varphi_s(\theta) = \ln(2 \psi_s(\theta))$. The saddle point method now states that it is the stationary points $\{\theta_j\}$ of $\varphi_s(\theta)$ that exponentially dominate for $N \gg 1$. Explicitly, 
\begin{align}
{\rm tr}_{S^z = 0}(\hat{\calS}) &\sim (-1)^{N/4} \sum_{j}  \frac{\exp[\frac{N}{2} \varphi_s(\theta_j)]}{\sqrt{-\pi N  \varphi_s''(\theta_j)}}.
\end{align}
To actually compute this, we need to find the \emph{dominant} solutions to $\varphi_s'(\theta) = 0$. A detailed analysis gives
\begin{align}
\!\!{\rm tr}_{S^z = 0}(\hat{\calS}) &\sim (-1)^{N/4}   \frac{(2\psi_s(\theta_0))^{N/2}}{\sqrt{-\pi N\, \partial_\theta^2\psi_s(\theta_0) / [\kappa_s^2\psi_s(\theta_0)]}},\!\!
\label{eq.lower_bound_asymptote_halfinteger_s}
\end{align}
where $\theta_0$ is a dominant saddle point, found from solving
\begin{align}
d_s \tan\theta_0 = \tan \frac{d_s \theta_0}{2}, \, \theta_0 \in (0, 2\pi d_s^{-1}).
\label{eq.tangent_equation}
\end{align}

Moreover, $\kappa_{s}$ is the degeneracy of the solution $\theta_0$ on the full unit circle. For $s = 1/2$, $\theta_0 = \pi/2$, and there is a degenerate solution at $-\theta_0 = -\pi/2$. So $\kappa_{1/2} = 2$. For all higher half-integer spin, $s = 3/2, 5/2, \dots$, there are in total $\kappa_s = 4$ degenerate solutions at $\theta_0, -\theta_0, \theta_0 + \pi, -\theta_0 + \pi$. Finally, for $d_s \gg 1$, Eq.~\eqref{eq.tangent_equation} approaches $2u_0 = \tan(u_0)$ with $u_0 = d_s \theta_0/2$. Numerical solution gives $u_0 \simeq 1.16556$. This allows us to compute the \emph{base} of the exponential growth in Eq.~\eqref{eq.lower_bound_asymptote_halfinteger_s} for $d_s \gg 1$. Explicitly, 
\begin{align}
b_s = 2\psi_s(\theta_0) \to \frac{2\sin^2(u_0)}{\sin(2 u_0/d_s)} \simeq \frac{\sin^2(u_0)}{u_0} d_s.
\label{eq.b_s_half_integer_s}
\end{align}
This shows that the base remains approximately proportional to $d_s$ in the half-integer case, but with an additional prefactor of $\sin^2(u_0)/u_0  \simeq 0.7246$. We compare the asymptotes in Eqs.~\eqref{eq.lower_bound_asymptote_halfinteger_s} and \eqref{eq.lower_bound_asymptote_integer_s} to the exact value calculated from Eq.~\eqref{eq.tr_S} in Fig.~\ref{fig:E0_dim_sublattice_sym}(a) and \ref{fig:E0_dim_sublattice_sym}(b). This shows remarkable agreement already for  $N \geq 8$. Moreover, Eq.~\eqref{eq.b_s_half_integer_s} is compared to exact numerics in Fig.~\ref{fig:E0_dim_sublattice_sym}(c), also showing very strong agreement across all $d_s = 2s + 1$.

\begin{table*}[t]
\centering
\caption{Trial states behind the lower edges in Figs.~\ref{fig:krylov_analysis_deep}(c) and \ref{fig:couplings} and the bounds of Sec.~\ref{sec.size_tdl}. $N_w$: spins in the window (the bound holds for $N \geq N_w$ and $N = \infty$); $a^2 = |\braket{\Psi(0)|\psi}|^2$ and $\epsilon$ for the normalized state (for the superposition, of its optimal combination at $J_\parallel T = 10^5$); MPS: bond dimension $D$ at the domain wall. Last columns: lower bound on $G_N(T)$, rounded down (exact: best of the optima at three times $T_0$; superposition: Eq.~\eqref{eq.span_bound}, with the combination optimized at each $T$). The figures use, at each $T$, the best available state. The three MPS at $J_\perp = J_\parallel$ are optimized at $J_\parallel T_0 \approx 3 \times 10^3$ (first), $10^5$ (second), and $5 \times 10^4$ (third, which continues the second with larger bond dimensions away from the domain wall).}
\label{tab.trial_states}
\begin{tabular}{llcccccccc}
\hline\hline
$J_\perp/J_\parallel$ & state & $N_w$ & $a^2$ & $\epsilon/J_\parallel$ & \multicolumn{5}{c}{$G_N(T) \geq$ at $J_\parallel T =$} \\
 & & & & & $10^3$ & $10^4$ & $10^5$ & $3 \times 10^5$ & $10^6$ \\
\hline
{1} & {MPS, $D = 2400$} & {192} & {0.439} & {$2.58 \times 10^{-4}$} & {0.411} & {0.057} & {$<10^{-3}$} & {$<10^{-3}$} & {$<10^{-3}$} \\
{1} & {MPS, $D = 2400$} & {192} & {0.422} & {$1.88 \times 10^{-4}$} & {0.407} & {0.092} & {0.001} & {$<10^{-3}$} & {$<10^{-3}$} \\
{1} & {MPS, $D = 2400$} & {192} & 0.386 & $1.06 \times 10^{-4}$ & 0.382 & 0.181 & 0.003 & {$<10^{-3}$} & {$<10^{-3}$} \\
\hline
2 & exact & 28 & -- & -- & 0.641 & 0.132 & 0.001 & $<10^{-3}$ & $<10^{-3}$ \\
2 & superposition & 120 & 0.544 & $8.90 \times 10^{-6}$ & 0.683 & 0.586 & 0.303 & 0.067 & 0.006 \\
{2} & {MPS, $D = 2400$} & {192} & {0.533} & {$7.64 \times 10^{-6}$} & {0.532} & {0.529} & {0.336} & {0.085} & {0.008} \\
\hline
3 & exact & 28 & -- & -- & 0.830 & 0.639 & 0.061 & 0.007 & $<10^{-3}$ \\
3 & superposition & 120 & 0.694 & $6.42 \times 10^{-6}$ & 0.806 & 0.714 & 0.491 & 0.147 & 0.016 \\
3 & MPS, $D = 128$ & 192 & 0.597 & $3.25 \times 10^{-6}$ & 0.596 & 0.596 & 0.539 & 0.306 & 0.051 \\
3 & MPS, $D = 1600$ & 192 & 0.597 & $1.94 \times 10^{-6}$ & 0.596 & 0.596 & 0.575 & 0.445 & 0.124 \\
{3} & {MPS, $D = 4000$} & {192} & {0.597} & {$1.52 \times 10^{-6}$} & {0.596} & {0.596} & {0.583} & {0.493} & {0.179} \\
\hline
{4} & {MPS, $D = 2400$} & {192} & {0.780} & {$6.83 \times 10^{-6}$} & {0.779} & {0.776} & {0.531} & {0.149} & {0.016} \\
\hline\hline
\end{tabular}
\end{table*}

\section{Additional symmetries for the $s=1/2$ XY model} \label{app.additional_symmetries_XY_spin_half}
In this Appendix, we describe the two additional symmetries appearing in the translationally invariant $s = 1/2$ XY ladder on top of the total magnetization $\hat{S}^z$, the reflection symmetries $\hat{\sigma}_h,\hat{\sigma}_v$ along and across the ladder (Sec.~\ref{subsec.spectral_analysis}; $\hat{\sigma}_h$ exchanges the two legs, $\hat{\sigma}_v$ maps rung $x$ to $N_x + 1 - x$) and the total spin flip $\hat{\calX}$. 

To facilitate this description, it is convenient to rewrite the ladder in terms of the rung eigenstates \cite{Znidaric2013}
\begin{align}
\ket{O} &= \left|\substack{\uparrow \\ \uparrow}\right\rangle, \; \ket{I} = \left|\substack{\downarrow \\ \downarrow}\right\rangle, \notag \\ 
\ket{S} &= \frac{1}{\sqrt{2}}\left[\left|\substack{\uparrow \\ \downarrow}\right\rangle - \left|\substack{\downarrow \\ \uparrow}\right\rangle \right], \; \ket{T} = \frac{1}{\sqrt{2}}\left[\left|\substack{\uparrow \\ \downarrow}\right\rangle + \left|\substack{\downarrow \\ \uparrow}\right\rangle \right].
\end{align}
In particular, this lets us write the rung part of the XY ladder Hamiltonian $\Ham_\perp = J_\perp \sum_{\braket{\bi,\bj}_\perp} (\hat{S}^x_\bi \hat{S}^x_\bj + \hat{S}^y_\bi \hat{S}^y_\bj)$ as
\begin{align}
\!\!\!\!\Ham_\perp \!=\! \frac{J_\perp}{2}\sum_{x = 1}^{N_x}\!\left[\ket{T_x}\bra{T_x} \!-\! \ket{S_x}\bra{S_x}\right] = \frac{J_\perp}{2}\!\left[\hat{N}_T \!-\! \hat{N}_S \right]\!.\!\!
\label{eq.Hperp_rung_states}
\end{align}
Hence, triplet, $\ket{T}$ and singlet, $\ket{S}$, rungs have rung energies $\pm J_\perp/2$, respectively. Also, the leg part of the XY ladder, $\Ham_\parallel = J_\parallel \sum_{\braket{\bi,\bj}_\parallel} (\hat{S}^x_\bi \hat{S}^x_\bj + \hat{S}^y_\bi \hat{S}^y_\bj)$ can be written as the sum of a hopping and scattering term $\Ham_\parallel = \Ham_{\rm hop} + \Ham_{\rm scat}$, with
\begin{align}
\!\!\Ham_{\rm hop} &= \frac{J_\parallel}{2}\sum_{x=1}^{N_x-1} \sum_{\substack{A = O,I \\B = S,T}}\left[ \ket{A_x B_{x+1}}\bra{B_x A_{x+1}} + {\rm H.c.}\right], \notag \\
\Ham_{\rm scat} &= \frac{J_\parallel}{2}\sum_{x=1}^{N_x-1} \bigg[\left( \ket{I_x O_{x+1}} + \ket{O_xI_{x+1}}\right) \notag \\
&\phantom{= \frac{J_\parallel}{2}\sum_{x=1}^{N_x-1} }\times \left(\bra{T_x T_{x+1}} - \bra{S_x S_{x+1}} \right) + {\rm H.c.} \bigg]. \!\!
\end{align}
The two additional symmetries can then be formulated in terms of projection operators, $\hat{P}_A = \ket{A}\bra{A}$, onto $A = O, I, S, T$. Firstly, one can show that 
\begin{align}
\hat{Q} = \sum_{x=1}^{N_x} \Big[\prod_{x_1 < x} \hat{R}_{x_1}\Big] [\hat{P}_{S,x} - \hat{P}_{T,x}]
\end{align}
commutes with the Hamiltonian. Here, $\hat{R} = \hat{P}_O + \hat{P}_I - \hat{P}_S - \hat{P}_T$. A state, $\ket{\Psi} = \ket{\dots B_1  \dots B_m \dots}$ with $m$ rungs of either the $S$ or $T$ type, $B \in \{S, T\}$, has the quantum number ($\hat{Q}$ eigenvalue)
\begin{align}
Q = \sum_{l = 1}^m (-1)^{l-1} s(B_l),
\label{eq.Q_eigenvalue}
\end{align}
with $s(S) = +1$, $s(T) = -1$. In particular, the domain wall state $\ket{\rm DW} = \ket{O\dots OI\dots I}$ with $N_x/2$ $O$'s and $I$'s, has $Q = 0$. Since $[\hat{Q},\Ham] =0$, this is conserved during time evolution. 

Secondly, we find that the XY ladder has a pseudospin symmetry. In particular, we let
\begin{align}
\hat{\eta}^+ &= \sum_{x=1}^{N_x} \Big[\prod_{x_1 < x} (-\hat{R}_{x_1})\Big] \ket{O_x}\bra{I_x}, \notag \\
\hat{\eta}^z &= \frac{1}{2} \sum_{x=1}^{N_x}\left[ \hat{P}_{O,x} - \hat{P}_{I,x}\right] = \frac{1}{2}\left[\hat{N}_O - \hat{N}_I \right].
\label{eq.pseudospin_operators}
\end{align}
Together with $\hat{\eta}^- = (\hat{\eta}^+)^\dagger$, these form an SU(2) Lie algebra: $[\hat{\eta}^+,\hat{\eta}^-] = 2 \hat{\eta}^z$ and $[\hat{\eta}^z, \hat{\eta}^{\pm}] = \pm \hat{\eta}^\pm$. Indeed, $\hat{\eta}^z$ is simply half the total magnetization, $\hat{\eta}^z = \hat{S}^z/2$, since $\hat{S}^z$ is diagonal in the rung basis and $S, T$ rungs have zero magnetization. This treats the fully polarized rungs, $\ket{I}$ and $\ket{O}$, as an effective spin-$1/2$ degree of freedom, but where the raising and lowering operators $\hat{\eta}^\pm$ are endowed with a Jordan--Wigner-like string. We, thus, find that $[\hat{\eta}^\alpha, \Ham] = 0$ for $\alpha = \pm, z$. Using $\hat{\boldeta}^2 = \hat{\eta}^z(\hat{\eta}^z+1) + \hat{\eta}^- \hat{\eta}^+$, we, thus, have two additional quantum numbers: $\eta \in \{0, 1/2, \dots, N_x/2\}$ and $\eta^z \in \{-\eta, -\eta + 1, \dots, +\eta\}$. Here, $\eta(\eta+1)$ is the usual eigenvalue of the total (pseudo)spin operator $\hat{\boldeta}^2$.

To form the smallest possible symmetry sectors, we need to know if the identified symmetries commute. To this end, we note that $\hat{Q},\hat{\boldeta}^2,\hat{\eta}^z$ mutually commute. Moreover, $\hat{Q}$ commutes with the horizontal reflection operator, $\hat{\sigma}_h$, and the total spin flip operator, $\hat{\calX} = \prod_\bi (2\hat{S}^x_\bi)$. It also commutes with vertical reflection $\hat{\sigma}_v$ in the $Q = 0$ sector. More precisely, $\hat{\sigma}_v \hat{Q} \hat{\sigma}_v = (-1)^{\hat{N}_S + \hat{N}_T - 1}\hat{Q}$: for $S^z = 0$ and even $N_x$, $\hat{\sigma}_v$ maps $Q \to -Q$, so it is a symmetry only within $Q = 0$. Likewise, $\hat{\sigma}_h$, $\hat{\sigma}_v$ commute with $\hat{\boldeta}^2,\hat{\eta}^z$, and with $\hat{\calX}$. The spin flip commutes with $\hat{\boldeta}^2$ but maps $\eta^z \to -\eta^z$, $\hat{\calX}\hat{\eta}^z\hat{\calX} = -\hat{\eta}^z$, so it labels states only for $\eta^z = 0$. 

As a result, we can form symmetry sectors $\{S^z = 0, X, \sigma_h, \sigma_v, Q = 0, \eta, \eta^z = 0\}$, which we utilize for the spectral analysis in Fig.~\ref{fig:spectral_analysis}. Since $\hat{\sigma}_h$ only changes the sign of $\ket{S}$, $\hat{\sigma}_h = (-1)^{\hat{N}_S}$, which equals $(-1)^{\hat{Q}/2}$ for $S^z = 0$ and even $N_x$. Hence $\sigma_h = +1$ throughout $Q = 0$, and it is not an independent label there. The domain wall, in turn, is not an eigenstate of $\hat{\boldeta}^2$: on configurations without $S$ and $T$ rungs, the string reduces to a staggered sign, and $\ket{\rm DW}$ becomes a pseudospin state $\ket{\Uparrow \dots \Uparrow \Downarrow \dots \Downarrow}$. It thus has weight $|\langle j, j; j, -j | \eta, 0\rangle|^2$ (Clebsch--Gordan coefficients, $j = N_x/4$) in every sector $\eta = 0, 1, \dots, N_x/2$, e.g., $0.25$, $0.45$, $0.25$, and $0.05$ for $N_x = 6$, and $\langle \hat{\boldeta}^2 \rangle = N_x/2$. Its dynamics thus involves several $\eta$ sectors, which are resolved separately only in the spectral analysis.

\section{GOE prediction for the adjacent gap distribution} \label{app.GOE_prediction}
In this Appendix, we write the explicit formulae used to compare to the GOE prediction for the adjacent gap distribution. In particular, Ref.~\cite{Atas2013} finds that the adjacent gap distributions for very large matrices drawn from the Gaussian Orthogonal Ensemble (GOE), Gaussian Unitary Ensemble (GUE) and Gaussian Symplectic Ensemble (GSE) are well described by $p_{\beta}(r) = p_{\beta}^0(r) + \delta p_\beta(r)$, with  
\begin{align}
p_\beta^0(r) &= N_\beta \frac{(r \!+\! r^2)^\beta}{(1 \!+\! r \!+\! r^2)^{1+3\beta/2}}, \nn \\
\delta p_{\beta}(r) &= \frac{C_\beta}{(1 \!+\! r)^2} \left[\left(r \!+\! r^{-1}\right)^{-\beta} \!-\! c_\beta \left(r \!+\! r^{-1}\right)^{-\beta-1}\right]\!. 
\end{align}
Here, $\beta = 1,2,4$ for the GOE, GUE and GSE, respectively. The term $p_\beta^0(r)$ gives the dominant part, in which $N_\beta$ is a normalization constant fixed by setting $\int_0^1 {\rm d}r\, p_\beta^0(r) = 1$. On top of this, $\delta p_\beta(r)$ gives a nonvanishing correction, in which $c_\beta$ is fixed by requiring $\int_0^1 {\rm d}r\, \delta p_{\beta}(r) = 0$, whereas $C_\beta$ is the sole fitting parameter. For the GOE in particular, we have $N_1 = 27/4$, $c_1 = 2(\pi - 2)/(4-\pi)$, and $C_1 \simeq 0.4668$. Numerical integration then gives $\braket{r}_{\rm GOE} = \int_0^1 {\rm d}r\, r \, p_1(r) \simeq 0.5307$.

\section{Trial states for the variational bound} \label{app.trial_states}
\begin{figure*}[t]
\centering
\includegraphics[width=0.85\textwidth]{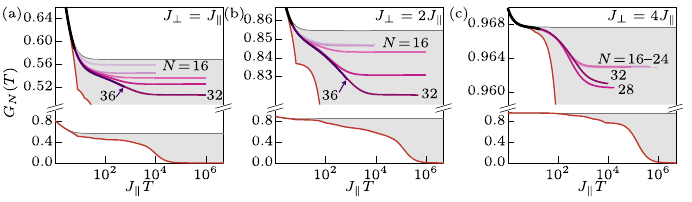}
\vspace{-0.35cm}
\caption{\textbf{Averaged Loschmidt amplitude at other couplings.}  As Fig.~\ref{fig:krylov_analysis_deep}(c), for (a) $J_\perp = J_\parallel$, (b) $J_\perp = 2J_\parallel$, and (c) $J_\perp = 4J_\parallel$. Top: $G_N(T)$ for $N = 16$--$36$ (light to dark; up to $N = 32$ in (c)), where {the last two convergents of Eq.~\eqref{eq.GN_cf} agree to $4 \times 10^{-4}$ ($5 \times 10^{-5}$ in (c))}; black: the infinite ladder from the $d_k$, as in Fig.~\ref{fig:krylov_analysis_deep}(c), which reach $J_\parallel T \approx 6$, $5$, and $19$ in (a)--(c). Grey: the region of $G(T)$ for the infinite ladder, bounded from below (red) by the trial states of App.~\ref{app.trial_states}. Bottom: the same region on $[0, 1]$ up to $J_\parallel T = 5 \times 10^6$.}
\label{fig:couplings}
\end{figure*}

The lower edges of the grey regions in Figs.~\ref{fig:krylov_analysis_deep}(c) and \ref{fig:couplings} follow from Eq.~\eqref{eq.cluster_bound} with explicit trial states $\ket{\psi}$ (Table~\ref{tab.trial_states}). The bound needs only three numbers: the overlap $\braket{\Psi(0)|\psi}$, the norm of $\ket{\psi}$, and the norm of $\Ham\ket{\psi}$. The state need not be the minimizer $\ket{\psi_*}$ of Eq.~\eqref{eq.GN_min}, since any shortcoming only weakens the bound, but the three numbers must be evaluated exactly. All our trial states approximate $\ket{\psi_*}$ at a fixed time $T_0$, that is, the domain wall filtered to energies $|E| \lesssim 1/T_0$.

\paragraph{Windows}
Each trial state lives on a window of $N_w$ spins centered on the domain wall, with $\ket{O}$ rungs to its left and $\ket{I}$ rungs to its right. We compute $\|\Ham\psi\|$ with one background rung on each side, which contains all hops out of the window; as explained in Sec.~\ref{sec.size_tdl}, one window then bounds $G_N(T)$ for every $N \geq N_w$ and for the infinite ladder.

\paragraph{Three kinds of trial states}
(i) On $N_w = 28$ spins, we compute $\ket{\psi_*}$ exactly in the symmetry sector of the domain wall. (ii) Larger windows are treated in a subspace of selected rung configurations. Starting from the exact optimum on $24$ spins, we alternately minimize $\bra{\psi}\Ham^2 + T_0^{-2}\ket{\psi} - 2\braket{\Psi(0)|\psi}$ in the subspace and add the configurations, reached by $\Ham^2$, with the largest gradient of this functional. All configurations reached by $\Ham$ are kept when $\Ham\ket{\psi}$ is formed, so $\|\Ham\psi\|$ is not truncated. We then take the best superposition of several such states, on windows of up to $120$ spins, and of the Krylov vectors $\ket{K_1}, \ket{K_3}, \dots, \ket{K_{25}}$ of the infinite ladder: for states $\ket{\psi_i}$,
\begin{align}
G_N(T) \geq \mathbf{d}^{\rm T}\big(M_0 + T^2 M_2\big)^{-1}\mathbf{d},
\label{eq.span_bound}
\end{align}
with $d_i = \braket{\Psi(0)|\psi_i}$, $(M_0)_{ij} = \braket{\psi_i|\psi_j}$, and $(M_2)_{ij} = \bra{\psi_i}\Ham^2\ket{\psi_j}$. Any combination of the $\ket{\psi_i}$ is itself a trial state, and we evaluate Eq.~\eqref{eq.cluster_bound} for the computed combination, so numerical errors in the inversion can only weaken the bound, not invalidate it. (iii) At the longest times, we use matrix-product states on $N_w = 192$ spins, with one tensor per rung and the conserved charge $\hat{Q}$ of App.~\ref{app.additional_symmetries_XY_spin_half} ($Q = 0$ for the domain wall) built in. They minimize the same functional at large $T_0$ in sweeps over pairs of neighboring tensors, with the largest bond dimension $D$ at the domain wall. The overlap is an exact contraction, and $\|\Ham\psi\|$ is obtained from an exact matrix-product representation of $\Ham\ket{\psi}$.

\paragraph{What limits the bound}
The window does not limit the bound; the energy $\epsilon$ of the trial state does, since the bound decays once $\epsilon T \gtrsim 1$. The optimal state $\ket{\psi_*}$ has a Schmidt spectrum with a long tail of small values, which the matrix-product state must reproduce. Hence $\epsilon$ decreases only slowly with the bond dimension $D$ (Table~\ref{tab.trial_states}), and each further decade in $T$ is costly.

\section{Strong-coupling perturbation theory} \label{app.strong_coupling}
Here, we derive the perturbative picture of Sec.~\ref{sec.size_pt} for the spin-$1/2$ XY ladder, $\Ham = \Ham_\perp + \Ham_\parallel$, and compare it with the infinite-ladder Krylov chains. {We treat the leg coupling $\Ham_\parallel$ as a perturbation of the rung coupling $\Ham_\perp$, that is, we expand in $\lambda = J_\parallel/J_\perp$.} In the rung basis of App.~\ref{app.additional_symmetries_XY_spin_half}, $O$ and $I$ rungs have rung energy zero and $T$ and $S$ rungs $\pm J_\perp/2$. On two neighboring rungs, the leg coupling acts as
\begin{align}
&\Ham_\parallel\ket{OI} = \Ham_\parallel\ket{IO} = \tfrac{J_\parallel}{2}\left(\ket{TT} - \ket{SS}\right), \notag \\
&\Ham_\parallel\ket{TT} = -\Ham_\parallel\ket{SS} = \tfrac{J_\parallel}{2}\left(\ket{OI} + \ket{IO}\right), \notag \\
&\Ham_\parallel\ket{AB} = \tfrac{J_\parallel}{2}\ket{BA}, \notag \\
&\Ham_\parallel\ket{OO} = \Ham_\parallel\ket{II} = \Ham_\parallel\ket{TS} = \Ham_\parallel\ket{ST} = 0,
\label{eq.V_rung}
\end{align}
for $A = O, I$ and $B = T, S$. Thus, $T$ and $S$ rungs hop through the $O/I$ background with amplitude $J_\parallel/2$, are created and annihilated in pairs on $OI$ and $IO$ bonds, and block each other when adjacent.

\begin{table}[tb]
\centering
\caption{Beginning of the infinite-ladder Krylov chain and {the weight $1 - w_{\rm core}$ outside the core}, compared with leading-order perturbation theory (PT), in units of $J_\parallel = 1$, with $r = J_\perp/J_\parallel${$\, = 1/\lambda$. $1 - w_{\rm core}$ of the chain: from its zero mode cut at $k = 25$; Eq.~\eqref{eq.w_core_app}: $\lambda^2/2 + \lambda^4/4$.}}
\label{tab.pt_chain}
\begin{tabular}{lccccc|c}
\hline\hline
$r$ & 3 & 4 & 6 & 10 & 12 & PT \\
\hline
$\beta_4^2$ & 1.950 & 1.971 & 1.986 & 1.995 & 1.997 & 2 \\
$\beta_5^2 - r^2$ & 2.473 & 2.485 & 2.493 & 2.498 & 2.498 & 5/2 \\
$\beta_6^2$ & 3.924 & 3.956 & 3.980 & 3.993 & 3.995 & 4 \\
{$1 - w_{\rm core}$} & {0.05926} & {0.03234} & {0.01409} & {0.005025} & {0.003484} & \\
{Eq.~\eqref{eq.w_core_app}} & {0.05864} & {0.03223} & {0.01408} & {0.005025} & {0.003484} & \\
\hline\hline
\end{tabular}
\end{table}

\paragraph{The core}
On the domain wall, $\Ham$ only creates a pair at its center, $\Ham\ket{\Psi(0)} = \tfrac{J_\parallel}{2}(\ket{\dots OTTI\dots} - \ket{\dots OSSI\dots})$, so that $\beta_2^2 = J_\parallel^2/2$. The next step adds the rung energy $\pm J_\perp$ of the pair, its hopping, and its annihilation, $\beta_3^2 = J_\perp^2 + J_\parallel^2$, and to leading order the chain continues with $\beta_{2n} = \calO(J_\parallel)$ and $\beta_{2n+1} \simeq J_\perp$ for the first few steps (Table~\ref{tab.pt_chain}). {The pair $TT$ ($SS$) has rung energy $J_\perp$ ($-J_\perp$), and its two rungs hop with amplitude $J_\parallel/2$ each, so it spreads over the energies $J_\perp - 2J_\parallel \leq E \leq J_\perp + 2J_\parallel$ (and the mirror band at $E < 0$). These are the bright bands of Sec.~\ref{sec.size_pt} [Fig.~\ref{fig:halo_data}(a)]. The weights of the zero mode, $d_k = \prod_{n=1}^{k}(\beta_{2n}/\beta_{2n+1})^2$, are therefore}
\begin{align}
{d_1 = \frac{\lambda^2}{2(1 + \lambda^2)}, \quad d_2 \simeq \lambda^4, \quad d_3 \simeq 4\lambda^6,}
\label{eq.d_pt}
\end{align}
{so each step multiplies $d_k$ by a factor of order $\lambda^2$, $d_k \sim \lambda^{2k}$. These rapidly decreasing weights form the core. Deeper in the chain, $d_k$ stops decreasing and the halo takes over (see below), marking the end of the core. The weight of the domain wall on the core is $w_{\rm core} = 1/(1 + \sum_{\rm core} d_k)$. Since $d_k \sim \lambda^{2k}$, only $d_1$ and $d_2$ enter to order $\lambda^4$,}
\begin{align}
{w_{\rm core} = \frac{1}{1 + d_1 + d_2} + \calO(\lambda^6) = 1 - \frac{\lambda^2}{2} - \frac{\lambda^4}{4} + \calO(\lambda^6),}
\label{eq.w_core_app}
\end{align}
since $d_1 = \lambda^2/2 - \lambda^4/2 + \calO(\lambda^6)$. The remaining weight, $1 - w_{\rm core} \simeq \lambda^2/2$, lies on the bright bands. After the fast initial decay, $J_\parallel T \gg 1$, these bands no longer contribute to $G(T)$ of Eq.~\eqref{eq.GN}, and $G(T)$ starts from $w_{\rm core}$. On the infinite-ladder chain, we take for $w_{\rm core}$ the weight $1/S_k$ of the zero mode cut at $k = 25$, $S_k = \sum_{k' \leq k} d_{k'}$; moving the cut anywhere between $k = 10$ and $25$ changes it by at most $2 \times 10^{-4}$ (at $J_\perp = 3J_\parallel$, much less at larger $J_\perp$), less than its deviation from perturbation theory. Table~\ref{tab.pt_chain} compares both; the corrections are of relative order $\lambda^2$ for the $\beta_n$ and $\lambda^4$ for $1 - w_{\rm core}$.

\paragraph{The halo}
{Near $E = 0$, the spectral measure $d\mu/dE$ of the domain wall [Eq.~\eqref{eq.dmu}] has a tail $E^2\, d\mu/dE \simeq C e^{-E^2/J_\parallel^2}$ on each side of $E = 0$; this defines its amplitude $C$, which we now derive. A configuration has zero rung energy if it contains as many $T$ as $S$ rungs. Exchanging the two legs maps $T \to T$ and $S \to -S$ and leaves $O$, $I$, the domain wall, and $\Ham$ unchanged, so the domain wall reaches only configurations with an even number of $S$ rungs. The simplest zero-energy configurations it reaches therefore contain two $T$ and two $S$ rungs. They are reached at fourth order in $\Ham_\parallel$: a pair $TT$ is created on the central bond, its two rungs hop one step apart, which turns the central bond into $OI$ again, and a pair $SS$ is created there (central six rungs shown),
\begin{align}
\ket{OOOIII} &\to \ket{OOTTII} \to \ket{OTOTII} \notag \\
&\to \ket{OTOITI} \to \ket{OTSSTI}, \notag
\end{align}
with the two hops also in the opposite order. The three intermediate configurations have rung energy $J_\perp$; the amplitude is the product of the four matrix elements of Eq.~\eqref{eq.V_rung}, $-(J_\parallel/2)^4$, divided by the three energy denominators, $(-J_\perp)^3$. The same process with $T \leftrightarrow S$ has intermediate energy $-J_\perp$ and the opposite sign. Altogether, the domain wall couples to the zero-energy configurations through}
\begin{align}
\ket{s} &= \frac{J_\parallel^4}{8J_\perp^3}\left(\ket{\dots OTSSTI\dots} - \ket{\dots OSTTSI\dots}\right), \notag \\
\braket{s|s} & = g^2 = {\frac{J_\parallel^2}{32}\,\lambda^{6}.}
\label{eq.portal}
\end{align}
At zero rung energy, the four rungs move by hopping and cannot pass each other, so they evolve as four free fermions with hopping $J_\parallel/2$, started on adjacent sites. Their return amplitude is $F_4(t) = \det_{0 \leq a,b \leq 3}[(-i)^{|a-b|} J_{|a-b|}(J_\parallel t)]$, with Bessel functions $J_m$, and their energy distribution, $\rho_{\rm 4f}(E) = \pi^{-1}\int_0^\infty dt\, {\rm Re}[F_4(t) e^{iEt}]$, is very close to a Gaussian, $\rho_{\rm 4f}(E) \simeq \rho_{\rm 4f}(0)\, e^{-E^2/J_\parallel^2}$ with $\rho_{\rm 4f}(0) = 0.5721/J_\parallel$. To second order in $\ket{s}$, the domain wall has the weight $|\braket{E|s}|^2/E^2$ on an eigenstate $\ket{E}$ of the four rungs, so that $d\mu/dE \simeq g^2 \rho_{\rm 4f}(E)/E^2$ (times $w_{\rm core} \simeq 1$), and
\begin{align}
C \simeq g^2\rho_{\rm 4f}(0) = 0.0179\, J_\parallel\, \lambda^6.
\label{eq.C_app}
\end{align}
Without adjustable parameters, this gives $C$ to within $10\%$ for $J_\perp \geq 6J_\parallel$; at $J_\perp = 3J_\parallel$, the measured $C$ is a third smaller, as higher orders matter there.

\paragraph{\texorpdfstring{{The halo in time and in Krylov space}}{The halo in time and in Krylov space}}
{By Eq.~\eqref{eq.GN}, the weight at energy $E$ enters $G(T)$ with the factor $1/(1 + E^2T^2)$. For $J_\parallel T \gg 1$, the core contributes $w_{\rm core}$, and the halo removes the part of its weight at $|E| \gtrsim 1/T$,
\begin{align}
G(T) \simeq w_{\rm core} - 2\int_0^\infty dE\, \frac{C}{E^2}\, \frac{E^2T^2}{1 + E^2T^2} = w_{\rm core} - \pi C T,
\label{eq.linear_app}
\end{align}
as long as $E^2\,d\mu/dE \simeq C$ holds at $E \approx 1/T$.} The chain cut after $2k+1$ sites has a zero mode, on which the domain wall has the weight $1/S_k$, and nonzero energies $\pm\theta_j$, which carry the rest of its weight and sample its spectrum with a resolution $2\theta_1(k)$. Where $E^2\,d\mu/dE \simeq C$, these energies are equally spaced, $\theta_j = (2j-1)\,\theta_1(k)$, and each carries the weight $\Delta E \times C / E^2 = 2 \theta_1 C/\theta_j^2$. Summing over all $j$, for both the positive and negative energies $\pm\theta_j$, the halo energies carry $\pi^2 C/[2\theta_1(k)]$, and
\begin{align}
\frac{1}{S_k} \simeq w_{\rm core} - \frac{\pi^2 C}{2\theta_1(k)} {= w_{\rm core} - \frac{\pi C\, t_k}{2},}
\end{align}
{with $t_k = \pi/\theta_1(k)$: the cut chain reproduces Eq.~\eqref{eq.linear_app} at $T = t_k/2$.} Numerically, $1/S_k$ is linear in $1/\theta_1(k)$ over the whole halo to about $1\%$. {Since $d_k = S_k - S_{k-1}$, on average $d_k \simeq (\pi C/2)\, S_k^2\, dt_k/dk$.} For $J_\perp \gtrsim 6J_\parallel$, $\theta_1(k)$ falls roughly as $k^{-1/2}$ within the accessible window ($k^{-0.58}$ at $J_\perp = 6J_\parallel$, $k^{-0.49}$ at $10J_\parallel$), so that $d_k$ falls roughly as $k^{-1/2}$; for $J_\perp = 3J_\parallel$ and $4J_\parallel$, $\theta_1(k)$ still decreases faster, and $d_k$ decays more slowly.

\section{\texorpdfstring{{Averaged Loschmidt amplitude at $J_\perp = J_\parallel$, $2J_\parallel$, and $4J_\parallel$}}{Averaged Loschmidt amplitude at other couplings}} \label{app.couplings}

Figure~\ref{fig:couplings} repeats Fig.~\ref{fig:krylov_analysis_deep}(c) at $J_\perp = J_\parallel$, $2J_\parallel$, and $4J_\parallel$, with Lanczos chains of up to $4.8 \times 10^5$ steps and the trial states of Table~\ref{tab.trial_states}. The lines start together and then peel off towards $N$-dependent plateaus. The lower bounds are $G \geq 0.18$ at $J_\parallel T = 10^4$ for $J_\perp = J_\parallel$, and $0.33$ and $0.53$ at $J_\parallel T = 10^5$ for $2J_\parallel$ and $4J_\parallel$.

\section{Chebyshev method for exact dynamics} \label{sec.chebyshev}
In this Appendix, we explain how the numerically exact temporal dynamics is implemented using the Chebyshev method \cite{TalEzer1984,Fehske2009}. In particular, we use the expansion of the time evolution operator $\hat{U}(\Delta t) = \exp(-i\Ham \Delta t)$ for a time step $\Delta t$ in terms of Chebyshev polynomials, $T_k(x)$, of the Hamiltonian \cite{Fehske2009}
\begin{align} \label{eq.chebyshev_expansion}
\!\!\hat{U}(\Delta t) = e^{-i a \Delta t}\left[c_0(b \Delta t) \!+\! 2 \sum_{k=1}^K c_k(b\Delta t) T_k(\Ham_r)  \right]. \!\!
\end{align}
Here, $\Ham_r = b^{-1}(\Ham - a\hat{\mathds{1}})$ is the shifted and rescaled Hamiltonian, whose spectrum must lie within $(-1,1)$. The Gershgorin disk theorem \cite{Gershgorin1931} bounds the spectrum of $\Ham$ by $l = \min_i[H_{ii} - \sum_{j\neq i}|H_{ij}|]$ and $h = \max_i[H_{ii} + \sum_{j\neq i}|H_{ij}|]$, where $H_{ij}$ are the matrix elements of $\Ham$ in the computational basis; for the sparse $\Ham$, these bounds are fast to compute. We set $a = (h+l)/2$ and $b = (1+\varepsilon)(h-l)/2$ with $\varepsilon = 0.01$, so that the spectrum of $\Ham_r$ lies within $[-(1+\varepsilon)^{-1}, (1+\varepsilon)^{-1}]$.

The expansion coefficients in Eq.~\eqref{eq.chebyshev_expansion} are $c_k(b\Delta t) = (-i)^k J_k(b\Delta t)$, with $J_k$ the Bessel functions of the first kind. They decay super-exponentially, $J_k(x) \sim k^{-1/2} (ex/2k)^k$, so the expansion becomes numerically exact for sufficiently high $K$. Instead of computing $T_k(\Ham_r)$, we use the recurrence \cite{Fehske2009}
\begin{align}
\ket{v_{k+1}} = 2\Ham_r \ket{v_k} - \ket{v_{k-1}}, 
\end{align}
with $\ket{v_0} = \ket{\Psi(t)}$ and $\ket{v_1} = \Ham_r\ket{v_0}$, so that $\ket{v_k} = T_k(\Ham_r)\ket{\Psi(t)}$, and Eq.~\eqref{eq.chebyshev_expansion} gives $\ket{\Psi(t+\Delta t)}$. We find this more stable than the Krylov-based \texttt{expv} routine in Julia.

\end{document}